\pdfoutput=1
\documentclass[aps,prd,amsmath,floats,floatfix, twocolumn,
superscriptaddress,nofootinbib,showpacs,longbibliography]{revtex4-1}

\usepackage[T1]{fontenc}
\usepackage[utf8]{inputenc}
\usepackage{lmodern}
\usepackage{verbatim}
\usepackage{float}

\usepackage[dvipsnames, usenames]{xcolor}
\definecolor{linkcolor}{rgb}{0.0,0.3,0.5}
\usepackage[hypertexnames=false, unicode, colorlinks=true, linkcolor=linkcolor,
citecolor=linkcolor, filecolor=linkcolor,urlcolor=linkcolor,
pdfusetitle]{hyperref}

\usepackage[all]{hypcap}
\usepackage{graphicx}
\usepackage{xspace}
\usepackage{amssymb}
\usepackage[normalem]{ulem} %
\usepackage{bm} %
\usepackage{orcidlink}

\usepackage{microtype}

\usepackage[english]{babel}
\usepackage{blindtext}

\graphicspath{%
  {figs/}%
}

\DeclareMathAlphabet{\mathpzc}{OT1}{pzc}{m}{it}

\newcommand{\h}{h}
\newcommand{\hlm}{h_{\ell m}}
\newcommand{\hlmC}{h^{\mathrm{C}}_{\ell m}}

\newcommand{\WFModel}{\texttt{NRSurE\_q4NoSpin}\xspace}
\newcommand{\WFModelPrec}{\texttt{NRSur7dq4}\xspace}
\newcommand{\WFModelQuad}{\texttt{NRSurE\_q4NoSpin\_22}\xspace}
\newcommand{\WFModelQC}{\texttt{NRHybSur3dq8}\xspace}

\newcommand{\WFModelgwNRHME}{\texttt{gwNRHME}\xspace}
\newcommand{\SEOB}{\texttt{SEOBNRv5EHM}\xspace}

\begin{document}

\title{Numerical relativity surrogate for gravitational waveforms\\ from eccentric nonspinning black hole binaries}

\newcommand{\Urithiru}{\affiliation{Urithiru Tower, Mountains of Ur
            Central Roshar, Greater Hexi / Emul Border}}
\newcommand{\UMassD}{\affiliation{Department of Mathematics, Center for Scientific Computing and Data Science Research, University of Massachusetts, Dartmouth, MA 02747, USA}}
\newcommand{\AEI}{\affiliation{Max Planck Institute for Gravitational Physics(Albert Einstein Institute), D-14476 Potsdam, Germany}}
\newcommand{\KITP}{\affiliation{Kavli Institute for Theoretical Physics (KITP), University of California Santa Barbara, CA 93106, USA}}
\newcommand{\Cornell}{\affiliation{Cornell Center for Astrophysics and Planetary Science, Cornell University, Ithaca, New York 14853, USA}}
\newcommand{\CaltechB}{\affiliation{Theoretical Astrophysics, Walter Burke Institute for Theoretical Physics, California Institute of Technology, Pasadena, California 91125, USA}}
\newcommand{\Caltech}{\affiliation{TAPIR 350-17, California Institute of Technology, 1200 E California Boulevard, Pasadena, CA 91125, USA}}
\newcommand{\Olemiss}{\affiliation{Department of Physics and Astronomy, The University of Mississippi, University, MS 38677, USA}}

\newcommand{\CENTRA}{\affiliation{CENTRA, Departamento de F\'{\i}sica, Instituto Superior T\'ecnico, Universidade de Lisboa, Avenida Rovisco Pais 1, 1049-001 Lisboa, Portugal}}
\newcommand{\Radboud}{\affiliation{Department of Astrophysics/IMAPP, Radboud University Nijmegen, P.O. Box 9010, 6500 GL Nijmegen, The Netherlands}}
\newcommand{\TorontoPhysics}{\affiliation{Department of Physics 60 St.~George Street, University of Toronto, Toronto, ON M5S 3H8, Canada}} %
\newcommand{\Tokyo}{\affiliation{Research Center for the Early Universe, University of Tokyo, Tokyo, 113-0033, Japan}}%
\newcommand{\GWPAC}{\affiliation{Nicholas and Lee Begovich Center for Gravitational-Wave Physics and Astronomy, California State University Fullerton, Fullerton, California 92834, USA}} %
\newcommand{\ChristopherNewport}{\affiliation{Christopher Newport University, Newport News, VA 23606, USA}}
\newcommand{\UTAustin}{\affiliation{Department of Physics and Weinberg Institute for Theoretical Physics, University of Texas at Austin, TX 78712, USA}}
\newcommand{\ICTS}{\affiliation{International Centre for Theoretical Sciences, Tata Institute of Fundamental Research, Bangalore 560089, India}}
\newcommand{\Coimbra}{\affiliation{CFisUC, Department of Physics, University of Coimbra, 3004-516 Coimbra, Portugal}}
\newcommand{\Balears}{\affiliation{Departament de Física, Universitat de les Illes Balears, IAC3 -- IEEC, Crta.~Valldemossa km 7.5, E-07122 Palma, Spain}}
\newcommand{\KingsLondon}{\affiliation{Theoretical Particle Physics and Cosmology Group, Physics Department, King's College London, Strand, London WC2R 2LS, United Kingdom}}
\newcommand{\VSM}{\affiliation{Department of Physics, Vivekananda Satavarshiki Mahavidyalaya (affiliated to Vidyasagar University), Manikpara 721513, West Bengal, India}}
\newcommand{\Oberlin}{\affiliation{Department of Physics and Astronomy, Oberlin College}}
\newcommand{\Wigner}{\affiliation{HUN-REN Wigner RCP, H-1121 Budapest, Konkoly Thege Mikl\'{o}s \'{u}t  29-33, Hungary}}
\newcommand{\Illinois}{\affiliation{The Grainger College of Engineering, Department of Physics \& Illinois Center for Advanced Studies of the Universe, University of Illinois Urbana-Champaign, Urbana, Illinois 61801, USA}}
\newcommand{\Texas}{\affiliation{Department of Physics and Weinberg Institute for Theoretical Physics, University of Texas at Austin, TX 78712, USA}}
\newcommand{\UIB}{\affiliation{Departament de F\'isica, Universitat de les Illes Balears, IAC3, \\ Carretera Valldemossa km 7.5, E-07122 Palma, Spain}}
\newcommand{\Northwestern}{\affiliation{Department of Physics and Astronomy, Northwestern University, Evanston, IL 60208, USA}}
\newcommand{\CornellPhysics}{\affiliation{Department of Physics, Cornell University, Ithaca, NY, 14853, USA}}
\newcommand{\CornellLepp}{\affiliation{Laboratory for Elementary Particle Physics, Cornell University, Ithaca, New York 14853, USA}}
\newcommand{\CaltechSpECTRE}{\affiliation{Theoretical Astrophysics 350-17, California Institute of Technology, Pasadena, CA 91125, USA}}

\author{Adhrit Ravichandran\,\orcidlink{0000-0002-9589-3168}}
\email{aravichandran@umassd.edu}
\UMassD

\author{Peter James Nee\,\orcidlink{0000-0002-2362-5420}}
\CaltechB
\AEI

\author{Tousif Islam}
\UTAustin

\author{Keefe Mitman\,\orcidlink{0000-0003-0276-3856}}
\Cornell

\author{Scott E. Field\,\orcidlink{0000-0002-6037-3277}}
\UMassD

\author{Vijay Varma\,\orcidlink{0000-0002-9994-1761}}
\UMassD

\author{Michael Boyle \orcidlink{0000-0002-5075-5116}}
\Cornell

\author{Andrea~Ceja~\orcidlink{0000-0002-1681-7299}}
\GWPAC
\Northwestern

\author{Lawrence E. Kidder\,\orcidlink{0000-0001-5392-7342}}
\Cornell

\author{Prayush Kumar\,\orcidlink{0000-0001-5523-4603}}
\ICTS

\author{Marlo Morales \orcidlink{0000-0002-0593-4318}}
\GWPAC

\author{Harald P. Pfeiffer\,\orcidlink{0000-0001-9288-519X}}
\AEI

\author{Antoni Ramos-Buades\,\orcidlink{0000-0002-6874-7421}}
\UIB

\author{Katie Rink \orcidlink{0000-0002-1494-3494}}
\UTAustin

\author{Hannes~R.~R\"uter\,\orcidlink{0000-0002-3442-5360}}
\CENTRA

\author{Mark A Scheel \orcidlink{0000-0001-6656-9134}}
\CaltechB

\author{Md~Arif~Shaikh\,\orcidlink{0000-0003-0826-6164}}
\VSM

\author{Daniel~Tellez\orcidlink{0009-0008-7784-2528}}
\GWPAC

\pagenumbering{arabic}
\hypersetup{pdfauthor={Ravichandran et al.}}

\date{\today}

\begin{abstract}
Eccentric compact binaries are expected to contribute to gravitational-wave observations by LIGO/Virgo/KAGRA and the future LISA mission, motivating fast and accurate waveform models. Yet eccentricity introduces oscillations on the orbital timescale that complicate traditional time-domain surrogate modeling. Recent work has shown that modeling the inspiral in the radial-phase domain aligns these oscillations across the parameter space, making the waveforms amenable to traditional surrogate modeling strategies. We utilize this new modeling technique to model the higher-order modes $(2,\pm1)$, $(2,0)$, $(3,\pm3)$, $(3,\pm2)$, $(3,\pm1)$, $(3,0)$, $(4,\pm4)$, $(4,\pm3)$, $(4,\pm2)$, $(5,\pm5)$, $(5,\pm4)$ for nonspinning eccentric binaries with mass ratios $q\leq4$ and eccentricities $\lesssim0.33$, where eccentricity is measured at $t=-3000M$ relative to peak amplitude and $M$ is the total mass. The training set for this model consists of $168$ numerical relativity simulations, augmented with $101$ duplications to enforce periodicity in the mean anomaly and to improve performance in the quasicircular limit. We also improve the accuracy of the dominant $(2,2)$ mode compared to previous eccentric surrogates. We find that this approach naturally carries over to the higher-order modes and that the surrogate model \WFModel faithfully reproduces the underlying numerical relativity waveforms, with maximum mismatches of $2.84 \times 10^{-4}$ and median mismatches of $8.13 \times 10^{-6}$ across the parameter space. The \WFModel surrogate---and the techniques used to build it---paves the way for high-accuracy parameter estimation with eccentric models, leading to improved astrophysical inference and tests of general relativity. 
\end{abstract}

\maketitle

\section{Introduction}
\label{sec:introduction}

The first gravitational wave (GW) detection from a binary black hole (BBH)
coalescence was made in 2015~\cite{Abbott:2016blz}. Since then, the
LIGO-Virgo-KAGRA (LVK) collaboration~\cite{TheLIGOScientific:2014jea,
TheVirgo:2014hva, KAGRA:2020tym, Aasi:2013wya} has reported $390$ compact binary coalescence detections across five observing runs~\cite{LIGOScientific:2026ctl, LIGOScientific:2026sit, LIGOScientific:2026wfs}, a majority of which are BBH mergers. 
These observations have provided unprecedented insights into the properties
of black holes and the dynamics of their mergers, which have been crucial for
testing general relativity in the strong-field
regime~\cite{LIGOScientific:2021sio, LIGOScientific:2026oim} and understanding the astrophysical
formation channels of BBH systems~\cite{LIGOScientific:2025pvj}. Gravitational radiation efficiently circularizes BBH orbits, so most BBH systems are expected to be quasicircular by the time they enter the sensitivity band of ground-based detectors~\cite{PhysRev.131.435}. However, some astrophysical
formation channels -- such as dynamical interactions in dense stellar
environments~\cite{Antonini:2017ash, Fragione:2020nib, Silsbee:2016djf,
Arca-Sedda:2018qgq, Vigna-Gomez:2020fvw} -- can produce BBHs that retain
non-negligible eccentricity in the LVK band. Detecting and characterizing such
mergers would provide important constraints on BBH formation channels, their
environments, and their dynamical evolution. A few candidate BBH events with
possible non-negligible eccentricity have recently drawn significant attention,
with multiple groups reporting tentative evidence for eccentricity in LVK
observations~\cite{Ramos-Buades:2023yhy, Morras:2025xfu, Gupte:2024jfe,
Clarke:2022fma, Planas:2025jny, Kacanja:2025kpr, Jan:2025fps, Pompili:2026yxq}.

Waveform models are required for a variety of applications in GW
astronomy, including detection, parameter estimation, and tests of general
relativity. Accurate eccentric waveform models are essential to avoid biased
source-parameter estimates, misleading population inferences, and spurious
evidence for deviations from general relativity~\cite{Ramos-Buades:2019uvh}.
This makes it increasingly important to include eccentricity in
GW modeling, particularly as detector sensitivities improve and
new space-based detectors become functional~\cite{LISA:2024hlh}. The Einstein
field equations for BBH systems have no general closed-form solutions, and
therefore numerical relativity (NR) is essential to access the strong-gravity
regime of eccentric comparable-mass binaries and to model the late inspiral,
merger, and ringdown. However, NR is impractical for direct use in
standard GW data analysis because of its high computational
expense~\cite{Wofford:2022ykb}, where a single simulation can at times take
multiple weeks to evolve a few orbits. Waveform evaluation times of a few tens
of milliseconds are desirable for efficient parameter estimation and detection given current detector sensitivities. Therefore, fast and accurate models that are trained on
NR waveforms are a crucial tool for GW astronomy.

NR surrogates are data-driven models that interpolate NR waveforms and remnant properties across the binary parameter space. Once trained, they can generate accurate predictions at parameter values not represented in the training set. These models provide fast predictions based directly on NR training data. Surrogate models for both waveforms~\cite{Blackman:2017pcm, Varma:2019csw, Islam:2021mha, Yoo:2022erv, Yoo:2023spi, Nee:2025nmh} and post-merger remnants~\cite{Varma:2019csw, Islam:2021mha, Gerosa:2018qay, Varma:2018aht, Reali:2020vkf, Islam:2023mob, Haegel:2019uop, Ravichandran:2026iec} are now widely available and routinely used in GW astronomy, with remnant surrogates also playing an important role in simulations of black hole populations in a variety of astrophysical environments~\cite{Barber:2024wtj}.

For eccentric BBH systems, waveform models that use post-Newtonian (PN) theory~\cite{Morras:2026fho}, PN-based inspiral--merger--ringdown constructions~\cite{Paul:2024ujx, Manna:2026hzd, Manna:2024ycx, Chattaraj:2022tay}, effective-one-body (EOB) methods~\cite{Gamboa:2026jht,Chiaramello:2020ehz}, and phenomenological approaches~\cite{Ramos-Buades:2026kbq,Planas:2025feq} exist in the literature. However, these models are limited in their accuracy at reproducing NR waveforms, applicability to the late inspiral and merger phases of eccentric BBH systems since they typically tune to a quasicircular merger--ringdown, and typically omit the $m=0$ modes, and several other higher-order modes.

These limitations motivate NR-trained surrogates that directly incorporate the NR data, do not assume a quasicircular merger--ringdown, and include a broader set of modes. On the other hand, surrogates are limited by the availability of a sufficiently large training set of simulations, and can have trouble extrapolating significantly beyond the parameter space of the training set. Therefore, they represent a complementary approach to the PN/EOB/phenomenological models, which can be evaluated across a broader parameter space.

The NR surrogate model \texttt{NRSur2dq1Ecc} was previously developed for equal-mass, nonspinning eccentric waveforms~\cite{Islam:2021mha}. More recently, \WFModelQuad was developed for the leading-order quadrupolar mode of unequal-mass nonspinning eccentric waveforms, modeling with respect to the radial phase to render the eccentricity-induced oscillations amenable to surrogate modeling~\cite{Nee:2025nmh}. Surrogate techniques have also been applied to semi-analytic eccentric waveforms: \texttt{InspiralESIGMASur}~\cite{Maurya:2025shc} similarly models inspiral waveforms in the mean-anomaly domain, while also enabling the modeling of longer waveforms.

In this paper, we extend \WFModelQuad to higher modes and improve the dominant $(2,2)$ mode. We build on its approach of modeling the inspiral in the radial-phase domain to align eccentricity-induced oscillations across the parameter space, then stitching an inspiral model to a separate merger--ringdown surrogate~\cite{Nee:2025nmh}. Compared to Ref.~\cite{Nee:2025nmh}, methodological improvements include a more accurate merger--ringdown stitching (see App.~\ref{sec:improvement_gpr_stitch}), extending the training set to better enforce the quasicircular limit (see Sec.~\ref{subsubsection:quasicircularity}), while we continue to implement the data duplication across the mean-anomaly boundaries like before to better capture periodicity (see the \textit{Inspiral} section of Ref.~\cite{Nee:2025nmh} and Sec.~\ref{subsubsection:periodicity}).  Taken together, these improvements yield a more accurate $(2,2)$ mode and enable accurate modeling of higher-order modes.

Because the eccentricity and mean anomaly are time dependent, we adopt the
following convention throughout the paper while referring to them. We define the reference time $t=0$ as the instant when the sum of the squared amplitudes of all available waveform harmonic modes,

\begin{equation}
\label{eq:waveform_amplitude}
A(t)=\sqrt{\sum_{\ell m} |\hlm (t)|^2} \,,
\end{equation}
reaches its maximum. This sum is carried out over all modes up to $\ell=5$. 
All other times are measured relative to this choice: when we write the
eccentricity or mean anomaly with a subscript, $X_{t'}$, we mean that $X$ is evaluated at time $t=t'$ under this convention. For example, $e_{-3000M}$ denotes the eccentricity at $t=-3000M$, where $M$ is the total mass of the binary system.

With this notation, we introduce the model \WFModel for gravitational waveforms from unequal-mass nonspinning eccentric BBHs 
The model includes the quadrupolar $(2,\pm2)$ mode and the higher-order modes
$(2,\pm1)$, $(2,0)$, $(3,\pm3)$, $(3,\pm2)$, $(3,\pm1)$, $(3,0)$, $(4,\pm4)$, $(4,\pm3)$, $(4,\pm2)$, $(5,\pm5)$, $(5,\pm4)$. It is valid for mass ratios $q \leq 4$, 
eccentricities $e_{-3000M}<0.33$, and mean anomalies $\ell_{-1200M} \in [0, 2\pi)$ radians. The reference times
for parameters were chosen to match the convention of \WFModelQuad~\cite{Nee:2025nmh}. The training set for this model consists of $168$ numerical relativity simulations, augmented with $101$ duplications to enforce periodicity in the mean anomaly and to improve performance in the quasicircular limit.

This paper is organized as follows. In Sec.~\ref{sec:methods}, we describe the methods used to build our models. In Sec.~\ref{sec:results}, we assess the accuracy of the models by comparing their errors to the resolution errors of the NR simulations and other semi-analytic models (Sec.~\ref{subsec:surrogate_errors}), the evaluation cost comparison of \WFModel and \SEOB~\cite{Gamboa:2024hli} (Sec.~\ref{subsec:evaluation_cost}), the degree of improvement in the quasicircular limit and mean anomaly boundaries (Sec.~\ref{subsec:qc_limit_and_periodicity}) and the extrapolation ability of our models (Sec.~\ref{subsec:extrapolation_ability}). Finally, in Sec.~\ref{sec:conclusion}, we discuss the validity and applications of the models and outline directions for future work. The appendices discuss the choice of the extension thresholds (App.~\ref{sec:thresholds}), the improvement from a fitted time shift for stitching (App.~\ref{sec:improvement_gpr_stitch}), and two alternative modeling strategies we tested: residual modeling of the late-time segment (App.~\ref{sec:MRD_residuals}) and local parametric fits for the inspiral (App.~\ref{sec:INSP_local_fits}).
\section{Methods}
\label{sec:methods}
\subsection{Parameter space coverage}
\label{subsection:parameter_space}
Relaxing the quasicircular restriction enlarges the BBH parameter
space by two additional dimensions. One can parameterize these extra dimensions
through a reference eccentricity $e$ and mean anomaly
$\ell$~\cite{Shaikh:2023ypz}. The former quantifies the deviation of the orbit
from a circle, while the latter describes the position of the binary away from
the periastron (point of closest approach) along its eccentric orbit at a given
time. There is no universally accepted, unambiguous definition of these
parameters in general relativity, but various proposals have been made~\cite{Islam:2025oiv,
Vijaykumar:2024piy}. We use a waveform-based definition following the
prescription in Refs.~\cite{Shaikh:2025tae,Shaikh:2023ypz}. The eccentricity is
computed by constructing interpolants through the instantaneous GW frequency
at periastron and apastron times, and using Eqs.~(4), (8) and (9) of
Ref.~\cite{Shaikh:2023ypz}. The mean anomaly is taken to be a piecewise linear
function, varying from $0$ to $2\pi$ between consecutive periastron times. We
use the \texttt{gw\_eccentricity}~\cite{gw_eccentricity_code} package using the
\texttt{AmplitudeFits} method~\cite{Shaikh:2023ypz} for the eccentricity and
mean anomaly computation.

The reference times chosen for the eccentricity and mean anomaly are $t = -3000M$ and $t = -1200M$, respectively, which are the same as those used in Ref.~\cite{Nee:2025nmh} for the $(2,2)$ mode surrogate. We find that the properties of the binary are better correlated to  quantities we would like to model~\cite{Ravichandran:2026iec}, and therefore we choose $-1200M$ for the mean anomaly. Because the eccentricity itself is difficult to extract that close to the merger to the same level of accuracy, we choose $-3000M$ for the eccentricity.

\begin{figure}[tb!] %
      \includegraphics{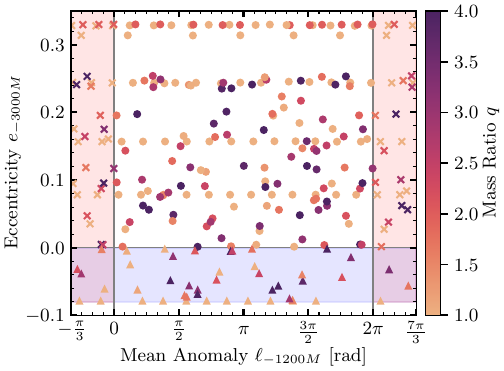}
      \caption{Projection of the three-dimensional parameter space for unequal-mass eccentric BBH inspirals on the $\ell_{-1200M}$--$e_{-3000M}$ plane with the mass ratio $q$ in color. Each circular marker represents an NR simulation generated using the Spectral Einstein Code (\texttt{SpEC}). As explained in Sec.~\ref{subsubsection:periodicity} (Sec.~\ref{subsubsection:quasicircularity}), crosses and triangles mark duplicated points used to enforce periodicity in $\ell_{-1200M}$ and quasicircularity at $e_{-3000M}=0$ via extending to negative eccentricities, respectively. The red region denotes the extended mean-anomaly domain and the blue region denotes the extension into negative eccentricities, with the purple region indicating the overlap between these two extensions. The original training set consists of $168$ simulations. After duplication, the final training set consists of $269$ simulations, with $55$ copies coming from mean anomaly duplication, and $46$ copies coming from the extension into negative eccentricities.}
      \label{fig:ParameterSpaceDuplicated}
\end{figure}

The parameter space for this model is three-dimensional, spanning mass ratio $q
\le 4$, eccentricity $e_{-3000M} < 0.33$, and mean anomaly $\ell_{-1200M} \in
[0, 2\pi)$ radians, using the conventions introduced in
Sec.~\ref{sec:introduction}. Figure~\ref{fig:ParameterSpaceDuplicated} shows the
coverage of this space where each circular marker corresponds to a
NR simulation performed with the Spectral Einstein Code
(\texttt{SpEC}). Our training set consists of $168$ simulations from the SXS
catalog~\cite{Scheel:2025jct} with identifiers \texttt{SXS:BBH:}[3731--3747, 3749--3776, 3778--3821, 4293--4332, 4357--4381, 4442--4455]. These simulations will be made public in an upcoming catalog release.

\subsection{Data extraction from simulations}
\label{subsection:data_extraction}

The waveform is extracted on spheres at several finite radii and extrapolated to future null infinity~\cite{SXSCatalog, Boyle:2009vi}. We choose to use the waveforms extracted using an extrapolation order of $n=2$. The extrapolated waveforms are then corrected for the linear drift of the center of mass~\cite{Boyle:2015nqa, scri}. We also discard waveform data corresponding to the first $1000M$ of each simulation to remove the initial transients known as ``junk radiation''. 
The waveform durations vary between about $7000M$ and $13400M$ after junk removal. While the waveforms in this catalog include memory, we remove the memory contribution from the waveforms in our dataset. This removal is done using the \texttt{sxs} package~\cite{boyle_2025_15412737} that uses the method described in Ref.~\cite{Mitman:2020bjf}.

The simulations use an adaptive time-stepper, so the waveform data are
sampled at nonuniform time intervals~\cite{SXSCatalog}. We use cubic splines to
interpolate the real and imaginary parts of each waveform mode onto a uniform
time grid with spacing $0.1M$, which is sufficient to resolve all frequencies of
interest, including near merger. We denote the resulting spherical harmonic
modes at future null infinity, scaled to unit mass and unit distance, by
$\hlm(t)$. 
The plus and cross polarizations can be represented
compactly as the complex strain $h=h_{+}-i h_{\times}$. In the binary's source frame, this strain is then
expanded as
\begin{equation}
    \h(t, \iota, \varphi_0) = \sum_{\ell=2}^{\infty} \sum_{m=-\ell}^{\ell}
        \hlm(t)\,{}_{-2}Y_{\ell m}(\iota, \varphi_0),
\label{Eq:spherical_harm}
\end{equation}
where ${}_{-2}Y_{\ell m}$ are the spin-weight $-2$ spherical harmonics, $\iota$ is the angle between the orbital angular momentum and the line of sight to the detector, and $\varphi_0$ is the azimuthal angle on the sky. 

For aligned-spin systems (nonspinning black holes are a subset of aligned-spin black holes), equatorial symmetry relates the modes at $(\ell, m)$ to their negative-$m$ counterparts by
\begin{align}
\h_{\ell,-m} &= (-1)^\ell\hlm^*, \qquad m\geq0,
\label{Eq:equatorial_symmetry}
\end{align}
therefore allowing us to only model the positive-$m$ modes, and use the above relation to obtain the negative-$m$ modes during surrogate evaluation. The same symmetry at $m=0$ also implies $\Im[\h_{20}] = 0$, and $\Re[\h_{30}]=0$ and therefore we only model $\Re[\h_{20}]$ and $\Im[\h_{30}]$ respectively (see Table~\ref{table:basis_tolerances}), and set the other component to zero during surrogate evaluation\footnote{This means that the zero components of $m=0$ modes are not modeled by the surrogate, and the final surrogate model simply returns a $0$ array for those components.}.

\begin{figure*}[thb!]
    \includegraphics{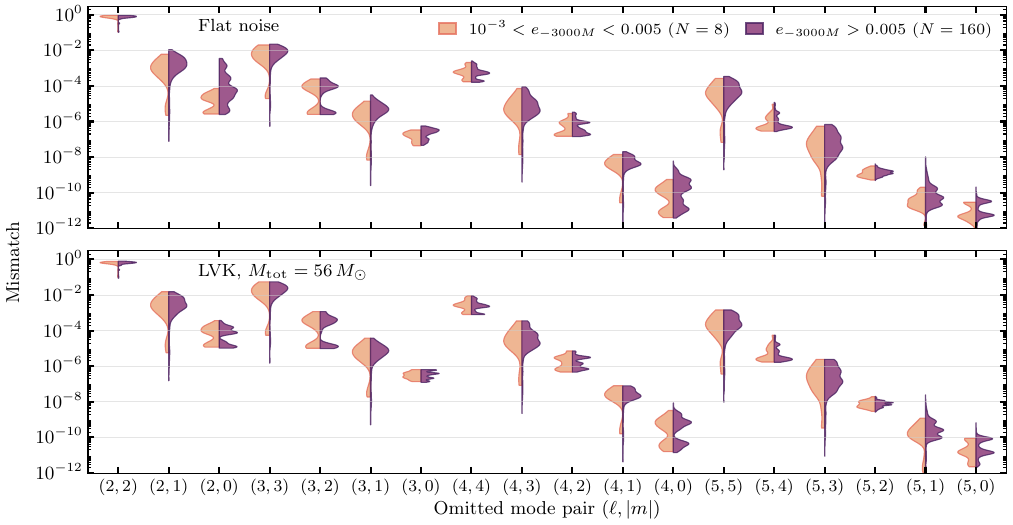}
    \caption{
        Mode-omission mismatches for the $168$ NR waveforms in Fig.~\ref{fig:ParameterSpaceDuplicated}, computed by removing each $(\ell,\pm m)$ pair from the strain containing all modes with $2\leq\ell\leq5$ ($m=0$ modes are removed once). The mismatches are optimized over time, orbital phase, and polarization and use the full processed waveform interval and $27$ source-frame sky locations. The upper panel uses flat noise; the lower panel uses the LVK noise curve at $M=56\,M_\odot$. Orange and purple halves show the $8$ simulations with $10^{-3}<e_{-3000M}<0.005$ and the $160$ with $e_{-3000M}>0.005$, respectively. Odd-$m$ comparisons exclude $|q-1|\leq10^{-3}$. Higher modes, particularly $m=0$ modes, are more important at higher eccentricity with flat noise. At current LVK sensitivity, the distributions are comparable across eccentricity groups, but omitting $(2,0)$ alone contributes mismatches of order $10^{-4}$.}
    \label{fig:mismatch_omit_flat_and_lvk}
\end{figure*}

In Fig.~\ref{fig:mismatch_omit_flat_and_lvk} we show the importance of individual mode pairs measured through optimized mode-omission mismatches for the $168$ NR waveforms shown in Fig.~\ref{fig:ParameterSpaceDuplicated}. Each comparison is computed between the strain containing all modes with $2\leq\ell\leq5$ and the same strain with the indicated $(\ell,\pm m)$ pair removed ($m=0$ modes are removed once). The upper panel adopts a flat-noise curve, while the lower panel uses a representative LVK noise curve at $M=56\ M_\odot$ in Eq.~\eqref{Eq:freq_domain_mismatch_def}. The mode importance is also categorized across two different eccentricity classes, $10^{-3}<e_{-3000M}<0.005$ (orange)
and $e_{-3000M}>0.005$ (purple). Nearly equal-mass cases with $|q-1|\leq10^{-3}$ are excluded from odd-$m$ pairs to avoid comparisons dominated by symmetry-suppressed amplitudes. With a flat-noise curve (upper panel), the higher purple medians indicate that higher modes, particularly $m=0$ modes, are more important for accurate waveform reconstruction in eccentric systems. At current LVK sensitivity (lower panel),
the two eccentricity distributions become comparable across all mode pairs, yet the $m=0$ modes remain relevant, with the $(2,0)$ mode alone contributing at the $\sim10^{-4}$ mismatch level.

Each simulation is labeled by the three parameters $(q,e_{-3000M},\ell_{-1200M})$. We define the mass ratio as $q=m_1/m_2\geq 1$, where $m_1$ and $m_2$ are the Christodoulou masses of the heavier and lighter black holes, respectively, obtained from the simulation. The eccentricity and mean anomaly are computed from the waveform modes using the prescription described in Sec.~\ref{subsection:parameter_space}. These labels specify each simulation's location in the surrogate's parameter space. 

\subsection{Post-processing and data decomposition}

\subsubsection{Time and phase alignment}
\label{subsubsection:time_phase_alignment}
After waveform extraction and junk removal, we apply the following post-processing steps to the training data. First, we shift the time arrays of all waveforms such that $t=0$ occurs at the peak of the total waveform amplitude $A(t)$ [Eq.~\eqref{eq:waveform_amplitude}], following the procedure outlined in Ref.~\cite{Blackman:2017pcm}.

We align the inertial frame at a reference time $t_{\mathrm{Align}}=-1300M$. The $\hat{z}$ direction is set along the direction of maximal emission~\cite{Boyle:2011gg}, given by the eigenvector with the largest eigenvalue of the matrix $\langle LL\rangle$, where $L$ is the angular-momentum operator acting on the waveform modes.For the nonprecessing systems considered here, this coincides with the direction of the orbital angular momentum.

In addition, the $\hat{x}$ direction is set along the line of separation from the lighter black hole to the heavier one, fixing the orbital phase to zero and thereby removing the $\pi$ degeneracy from the system's orbital phase. This is done using the black holes' coordinate centers. Finally, we rotate the waveform modes such that at $t_{\mathrm{Align}}$, the inertial frame coincides with the co-orbital frame.

\subsubsection{Transforming into the co-orbital frame}
\label{subsubsection:coorbital_frame}
We model the waveform modes in the co-orbital frame as the data pieces are slowly varying functions of time in this frame~\cite{Varma:2018mmi, Islam:2021mha}. This frame is defined as:
\begin{gather}
    \label{Eq:coorb_frame}
    \hlmC = \hlm ~e^{\mathrm{i} m \phi_\mathrm{orb}}, \\
    \label{Eq:AmpPhase_22}
    \h_{22} = |h_{22}| ~e^{-\mathrm{i} \phi_{22}}, \\
    \phi_\mathrm{orb} = \frac{\phi_{22}}{2},
    \label{Eq:orb_phase}
\end{gather}
where $\hlm$ is the inertial frame waveform, $\phi_\mathrm{orb}$ is the
orbital phase, and $\phi_{22}$ is the phase of the $(2,2)$ mode.
Equation~\eqref{Eq:orb_phase} defines the waveform-derived
phase $\phi_{\mathrm{orb}}$ used by our co-orbital rotation.
This choice yields more compressible data pieces without
requiring identification with a coordinate orbital phase that
is more complicated for eccentric systems.
The transformation is easily invertible, and we assess
the resulting surrogate through the accuracy of the
reconstructed inertial-frame waveforms.
For $\h_{22}$,
the chosen data pieces
are the amplitude $|h_{22}|$ and phase $\phi_{22}$, while for the higher modes, we
directly model the real and imaginary parts of $\hlmC$.

Since the co-orbital rotation is unity for $m=0$ modes, the $m=0$ restrictions of Sec.~\ref{subsection:data_extraction} apply in both the inertial and co-orbital frames.

Note that for eccentric systems, transforming to the co-orbital frame removes only the orbital-phase rotation from the higher modes, but not the orbital-timescale oscillations induced by eccentricity. Therefore we further decompose the data pieces into inspiral and late-time segments, as described in Sec.~\ref{subsubsection:insp_mrd_decomposition}.

\subsubsection{Inspiral and late-time decomposition, and re-parameterization in radial phase}
\label{subsubsection:insp_mrd_decomposition}
Following the approach in Ref.~\cite{Nee:2025nmh} for $h_{22}$
data pieces, we further decompose each
$\hlmC$ 
and model the inspiral segment and a late-time segment (that includes late inspiral, merger, and ringdown) separately for all the modes in the co-orbital frame.

The periastron passages in time are identified via the \texttt{AmplitudeFits} method in \texttt{gw\_eccentricity}~\cite{gw_eccentricity_code}, which is computed from the waveform modes
using the method described in Ref.~\cite{Shaikh:2023ypz}.

The inspiral segment starts at the beginning of the waveform and ends at the first periastron passage after $t = -1200M$.
The late-time segment always starts at $t_{\mathrm{Align}}$
and ends at $t=75M$. Since $t_{\mathrm{Align}}=-1300M$,
the region of overlap is always at least $100M$ long, which we find is
sufficient for stitching the two parts together for all harmonic modes. The stitching procedure is described in detail in Sec.~\ref{subsec:surrogate_evaluation}.
This procedure implies that the time interval covered by the inspiral segment differs between simulations, since the radial period varies across the parameter space.

We use the relativistic anomaly~\cite{Gamboa:2024imd}
as the radial-phase variable for re-parameterizing the
inspiral waveforms. We compute its time evolution by
solving the following quasi-Keplerian equations:
\begin{subequations}
    \label{eq:PNQK}
    \begin{align}
        \dot{e}_{\rm QK}    & = -\frac{\nu e_{\rm QK} x^4}{M} \left[\frac{\left(121 e_{\rm QK}^2+304\right)}{15 \left(1-e_{\rm QK}^2\right)^{5/2}} + \text{3PN terms}\right], \label{eq:e} \\
        \dot{\zeta} & = \frac{x^{3/2}}{M}\left[\frac{ (1+e_{\rm QK} \cos\zeta)^2}{\left(1-e_{\rm QK}^2\right)^{3/2}} + \text{3PN terms}\right], \label{eq:zeta}           \\
        x           & = (M \Omega)^{2/3} \left[\frac{\left(1-e_{\rm QK}^2\right) }{(1+e_{\rm QK} \cos\zeta)^{4/3}} + \text{3PN terms}\right], \label{eq:xOmega}
    \end{align}
\end{subequations}
where $e_{\rm QK}$ corresponds to the quasi-Keplerian eccentricity, 

$\zeta$ the relativistic anomaly, $\nu=m_1m_2/M^2$ the symmetric mass ratio, $\Omega$ the instantaneous orbital frequency of the binary, and $x$ the dimensionless orbit-averaged orbital frequency. The full $3$PN equations can be found in Ref.~\cite{Gamboa:2024imd}. To solve these equations, one must supply $(q, \chi_i, \Omega(t), e_{\mathrm{start}}, \zeta_{\mathrm{start}})$, 
where $\chi_i$ ($i=1,2$) are the dimensionless spins of the two black holes, and $(e_{\mathrm{start}}, \zeta_{\mathrm{start}})$ are the initial values of the eccentricity and relativistic anomaly required by the system of equations at the starting frequency, respectively.
Since we are restricted to nonspinning systems, we set $\chi_i=0$, and use the mass ratio $q$ extracted from the simulation.
For $\Omega(t)$, we use a waveform-based frequency
estimate following Ref.~\cite{Boyle:2013nka}. This method
determines the instantaneous angular velocity of the
radiation by finding the rotation that minimizes the
waveform's time variation, integrated over the sphere.
For the nonprecessing systems considered here, this
rotation is about the fixed orbital angular momentum
axis. We use its rotation rate as $\Omega(t)$ in
Eqs.~\eqref{eq:PNQK} to evolve the radial phase.
This is a change from the previous approach in Ref.~\cite{Nee:2025nmh} of using the black holes' coordinate centers to compute the orbital frequency for solving the ordinary differential equations (ODEs) in Eqs.~\eqref{eq:PNQK}. We find that this change does not affect the accuracy of our surrogate model,
but it generalizes the radial-phase evolution to waveform data that does not have the
black holes' coordinate centers available. 

\begin{figure*}[thb!]
    \includegraphics{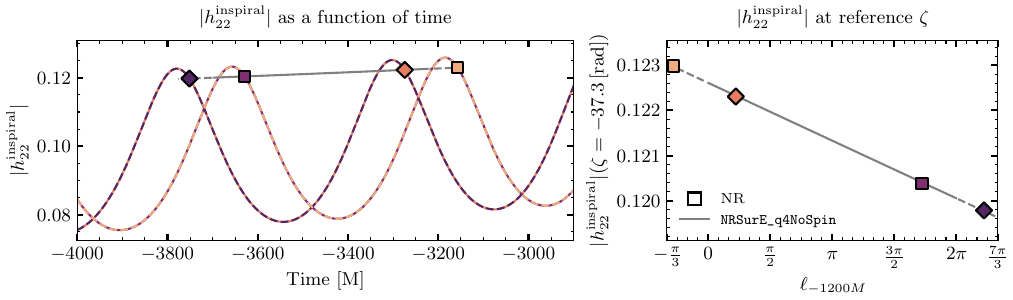}
    \caption{
        $|h_{22}|$ at $q=2$ and $e_{-3000M}=0.15$ for four values (two original and two duplicated) of $\ell_{-1200M} \in (-\pi/3, 7\pi/3)$ for the inspiral segment. 
        \textbf{Left:} $|h_{22}|$ as a function of time, where the colors of the lines correspond to the different $\ell_{-1200M}$ values as per the plot on the right. The marked points along the gray line across different times correspond to the same radial-phase point ($\zeta=-37.3$), i.e., an empirical interpolation (EI) node (see Sec.~\ref{subsec:modeling_procedure}) in the radial-phase domain. In the plot, the same marker shapes correspond to a single simulation and its duplicated data, where the duplicated data have $\ell_{-1200M}$ outside $[0, 2\pi)$. 
        \textbf{Right:} $|h_{22}| (\zeta=-37.3)$ plotted as a function of $\ell_{-1200M}$. The solid line corresponds to the surrogate evaluation within the usual $[0, 2\pi)$ range, while the dashed line corresponds to the surrogate evaluation in duplicated data region. In addition to making the data pieces more compressible, the radial-phase domain makes the underlying function that the Gaussian process regression (GPR) fit learns easier to model, as can be seen from the approximately linear trend in $\ell_{-1200M}$. The two plots together depict that duplicated data at an EI node in the radial-phase domain is a different part of the original data piece in the
        time domain.}
    \label{fig:meanAno_extension_INSP}
\end{figure*}

Let $t_p$ denote the time of the first waveform periastron, and let $e_{\rm gw}$
and $\ell_{\rm gw}$ denote the waveform-based eccentricity and mean anomaly
defined in Sec.~\ref{subsection:parameter_space}. The waveform-based mean
anomaly and the relativistic anomaly should agree at periastron passages, where
$\ell_{\rm gw}=\zeta=0\pmod{2\pi}$. We therefore initialize
$e_{\mathrm{start}}=e_{\rm gw}(t_p)$ and $\zeta_{\mathrm{start}}=0$. While
$e_{\rm gw}\neq e_{\rm eob}$, we find that it is sufficiently close for our purposes.
In the future, the construction of the relativistic anomaly could be improved through conducting an optimization procedure to determine $e_{\rm start}$, using $e_{\rm gw}$ as an initial guess. 
We integrate the ODE system described in Eqs.~\eqref{eq:PNQK} throughout the inspiral to obtain $\zeta(t)$. Since $\zeta(t)$ is used only as the inspiral segment's domain, we integrate only up to the inspiral's end. This endpoint is at a periastron, where $\zeta$ is an integer multiple of $2\pi$ by construction. We subtract multiples of $2\pi$ from $\zeta(t)$ to ensure it ends at $\zeta=0$.

At this stage, we have the inspiral waveform modes and $\zeta(t)$ sampled on a uniformly spaced inspiral time array, which is different for each simulation. We therefore sample a uniformly spaced radial phase, which we choose to be $\zeta \in [-24\pi, 0]$ with spacing $\Delta \zeta=0.001$, and interpolate the inspiral waveform modes and time to this. The lower limit, $\zeta=-24\pi$%
, is set by the largest number of radial cycles common to all inspiral segments in the training set, and the upper limit is set to be $\zeta=0$, which corresponds to the first periastron passage after $t=-1200M$. The inspiral data pieces therefore by construction span a fixed number of radial cycles, and the length of the inspiral segment in the time domain varies with the parameters. We then get re-parameterized inspiral waveforms as a function of $\zeta$ instead of $t$. 

For the inspiral segment, the time $t^{\mathrm{inspiral}} = t^{\mathrm{inspiral}}(\zeta; q, e_{-3000M}, \ell_{-1200M})$ now becomes a new data piece to model as a function of $\zeta$.
For additional compressibility, another
alignment is done to this data piece by applying a shift such that $t(\zeta=0)=0$ for all simulations. This necessarily means that while stitching together the inspiral and late-time waveforms after evaluations of the inspiral data pieces, this time shift will have to be undone. This is done by saving this time shift for each simulation, and modeling it as a Gaussian process regression (GPR) fit, $\delta t(q, e_{-3000M}, \ell_{-1200M})$, which we call \texttt{tsGPR} (see App.~\ref{sec:improvement_gpr_stitch} for more details). 
Once trained, this fit can then be evaluated alongside the inspiral data pieces, the time shift can be applied to the time data piece, and the inspiral waveform modes can then be mapped back to time domain for stitching.

In the inspiral segment, $\phi_{22}$ is also aligned to be $0$ at $\zeta=0$, which makes the phase data piece more compressible to model as a surrogate. During evaluation time (see Sec.~\ref{subsec:surrogate_evaluation}), after the time shift is undone and before stitching the inspiral and late-time segments, this phase shift is undone via a rotation to the $(2,2)$ mode such that $\phi_{22}=0$ at $t^{\rm inspiral} = -1300M$, which is where we set $\phi_{22}=0$ for the late-time segment.

The late-time data pieces are modeled directly in the time domain. This is because as we push the PN equations in Eqs.~\eqref{eq:PNQK} into the strong-field regime, their quality decays. 
Modeling in the time domain is viable for the short late-time data pieces for the following reasons: (i) the late-time segments typically span a few radial periods, which results in very little dephasing in terms of eccentricity-induced oscillations%
, and (ii) short data pieces are more compressible. The common domain for the late-time data pieces is $t\in[-1300M, 75M]$ at a uniform spacing of $\Delta t=0.1M$.
We also tested modeling these data pieces as residuals with respect to \WFModelQC~\cite{Varma:2018mmi}, but found no improvement (see App.~\ref{sec:MRD_residuals}).

\subsection{Enforcing periodicity}
\label{subsubsection:periodicity}

The reference mean anomaly $\ell_{-1200M}$ is a cyclic parameter, in the sense that systems with mean anomaly $\ell_{-1200M}$ differing by $2\pi$ correspond to the same physical system. Consequently, we expect the full surrogate waveform evaluations to be periodic, in other words, they should agree at $\ell_{-1200M}=0$ and $\ell_{-1200M}=2\pi$ for a fixed mass ratio and eccentricity. This physical equivalence imposes consistency requirements on the underlying data pieces. However, the parametric fits for the data pieces do not naturally learn this periodicity from the existing data since there are no samples exactly at the mean anomaly boundaries consistently across the $q$--$e_{-3000M}$ subspace. 
GPR fits can extrapolate poorly, so the lack of training points on the boundary degrades the fit quality in its vicinity.
To improve consistency across the boundary, we extend the training domain beyond $[0,2\pi)$ by duplicating data near its endpoints. This ensures that the GPR fits do not extrapolate at the boundary, thereby increasing accuracy in that region. The duplication
procedure differs between the inspiral and late-time data pieces, as described below.

The late-time data pieces are periodic, so we extend the $\ell_{-1200M}$ domain of the surrogate by adding copies of the data piece to the training set where we offset the mean anomaly by $\ell_{-1200M} \pm 2\pi$ at the same $q$ and $e_{-3000M}$. The inspiral data pieces are not actually periodic in $\ell_{-1200M}$, and systems differing by $\ell_{-1200M} \rightarrow \ell_{-1200M} \pm 2\pi$ correspond to the same physical configuration, but shifted by one radial period in the opposite direction.\footnote{The underlying idea behind this is that the shift applied to the $\ell_{-1200M}$ needs to also be applied to $\zeta$. For example, a $+2\pi$ shift in $\ell_{-1200M}$ corresponds to a $+2\pi$ shift in $\zeta$, which is equivalent to shifting the reference periastron (the one at which $\zeta$ is aligned to $0$) to the one before the current one. The exact opposite is true for a $-2\pi$ shift.}

This increases the size of the mean anomaly parameter subspace to $\ell_{-1200M} \in (-\delta \ell, 2\pi + \delta \ell)$, where $\delta \ell$ is the threshold up to which the mean anomaly is duplicated. We find that $\delta \ell=\frac{\pi}{3}$ works well for our case (see App.~\ref{sec:thresholds} for more details). Figure~\ref{fig:meanAno_extension_INSP} illustrates this extension, where in the left panel $|h_{22}^{\rm inspiral}|$ is shown for a few cases at fixed $q=2$ and $e_{-3000M}=0.15$ for four different values of $\ell_{-1200M}$ within the extended domain, two of which are duplications. The right panel shows the corresponding values of $|h_{22}^{\rm inspiral}|$ at a fixed radial-phase point as a function of $\ell_{-1200M}$, the quantity the GPR fits model at empirical interpolation (EI) nodes (see Sec.~\ref{subsec:modeling_procedure}). The duplicated points ensure that the 
extension of the GPR fits is consistent across the boundary such that the reconstructed surrogate (see Sec.~\ref{subsec:surrogate_evaluation}) has the desired periodic behavior at the $\ell_{-1200M}$ boundaries.

We emphasize that this extension of the $\ell_{-1200M}$ subspace is only for improving the surrogate's parametric fits near and at $\ell_{-1200M} = 0$ and $2\pi$, and we never evaluate the surrogate outside the regular $[0, 2\pi)$ domain. This duplication improves the periodicity of the surrogate near the boundaries, but it does not impose it exactly, as evidenced by the nonzero boundary errors in Fig.~\ref{fig:l2error_sur_boundaries}.

\subsection{Enforcing the quasicircular limit}
\label{subsubsection:quasicircularity}

At $e_{-3000M}=0$, the model should reduce to a quasicircular model, and the
mean anomaly becomes a degenerate parameter. For this to happen, the parametric
fits for the data pieces need to learn this dependence, in particular learn the
behavior at $e_{-3000M}=0$. But our parameter space does not have any
simulations exactly at $e_{-3000M}=0$, which cannot be achieved in practice with NR initial data. The best we can do is to have simulations with very small
eccentricities $e_{-3000M} \sim 10^{-5}$. 
However, for such systems, it is very difficult to accurately measure the mean anomaly via the prescription that we use~\cite{Shaikh:2023ypz}. For these reasons, we extend our parameter space to negative eccentricities $e_{-3000M}<0$, which are unphysical, but allow the parametric fits to learn the correct behavior at the quasicircular limit without having to extrapolate, which is where parametric fits for surrogates are known to perform more poorly (see Sec.~\ref{subsec:extrapolation_ability}, App.~A of Ref.~\cite{Varma:2019csw} and Sec.~VII~C of Ref.~\cite{Varma:2018aht}).

Since negative eccentricities are unphysical and do not exist in reality, we make the following approximation to extend the parameter space to negative eccentricities. In the prescription in Ref.~\cite{Shaikh:2023ypz}, the eccentricity is computed via localizing periastron and apastron passages, constructing interpolants through the instantaneous GW frequency at these points, and then using the following equations:
\begin{subequations}
\begin{align}
    e_{\omega_{22}}(t) &= \frac{\sqrt{\omega^p_{22}(t)} - \sqrt{\omega^a_{22}(t)}}{{\sqrt{\omega^p_{22}(t)}} + \sqrt{\omega^a_{22}(t)}} , \label{eq:e_omega22}\\
    e_{\rm gw} &= \cos(\Psi/3) - \sqrt{3}\sin(\Psi/3) , \label{eq:egw}\\
    \Psi &= \arctan{\frac{1-e^2_{\omega_{22}}}{2e_{\omega_{22}}}},
\end{align}
\label{eq:gw_eccentricity}
\end{subequations}

\noindent where $\omega^{p}_{22}(t)$ and $\omega^{a}_{22}(t)$ are interpolants through the instantaneous $(2,2)$-mode GW frequency at periastron and apastron passages, respectively, $e_{\omega_{22}}$ is the corresponding frequency-based eccentricity estimator, and $\Psi$ is an auxiliary angle. We use $e_{\rm gw}$ evaluated at the prescribed reference time to label each system.

At zero eccentricity, the interpolants overlap making the numerator in Eq.~\eqref{eq:e_omega22} zero, and so the eccentricity is zero. We therefore extend the parameter space to negative eccentricities by swapping the roles of periastron and apastron passages~\cite{Nee:2025zdy}. This makes the numerator in Eq.~\eqref{eq:e_omega22} negative, and so the eccentricity becomes negative.\footnote{Note that $e_{\rm gw}(-e_{\omega_{22}}) \neq -e_{\rm gw}(e_{\omega_{22}})$ in Eq.~\eqref{eq:gw_eccentricity}. Equation~\eqref{eq:egw} is obtained by choosing a particular root of the cubic polynomial in Eq.~(20) of Ref.~\cite{Ramos-Buades:2022lgf}. The extension to negative eccentricities comes from choosing a different root of that equation.} This is a good approximation for small eccentricities, but will break down for larger eccentricities. 

In practice, this extension is done differently for the inspiral and late-time segments. For the late-time segment, we add the same time-series to the dataset with $e_{-3000M} \rightarrow -e_{-3000M}$ and $\ell_{-1200M} \rightarrow \ell_{-1200M} \pm \pi$, where the sign is chosen to keep $\ell_{-1200M}$ inside $(-\delta\ell,2\pi+\delta\ell)$. Note that there are a few points where either sign would be a valid choice to keep the point inside the desired extended range, and for those we randomly assign a sign so as not to over-duplicate data and add to the GPR evaluation cost. For a given simulation, the same sign is used for both the inspiral and late-time segments.

The motivation behind the $\pi$ shift to $\ell_{-1200M}$ is to visualize $(e_{-3000M},\ell_{-1200M})$ as polar coordinates on the eccentricity ($\equiv (e_{-3000M} \cos{\ell_{-1200M}}, e_{-3000M} \sin{\ell_{-1200M}})$) plane. The quasicircular limit is the origin, where $\ell_{-1200M}$ is degenerate just like the polar angle at $r=0$. The transformation $(e_{-3000M},\ell_{-1200M}) \to (-e_{-3000M},\ell_{-1200M}\pm\pi)$ takes us to the same point on the plane, which we treat as duplications to negative eccentricities for our data pieces.

For the inspiral segment, instead of mapping the data piece
between periastron passages, we map the data piece between apastron passages on the same radial-phase domain $\zeta(t)$. In other words, $\zeta=0$ is set to be at the first apastron passage after $t=-1200M$ instead of the first periastron passage. The inspiral data pieces are then sampled on a uniform radial-phase grid $\zeta \in [-24\pi, 0]$ as before, and the parametric fits are trained on this extended dataset. The ODE system in Eqs.~\eqref{eq:PNQK} is not re-integrated for negative eccentricities, and the existing $\zeta(t)$ is used to sample the negative eccentricity inspiral data pieces with the apastron chosen as the alignment point as mentioned above. Like before, $\phi_{22}=0$ at $\zeta=0$. The time shift is also applied to $t^{\rm inspiral}$ like before, but note that $\delta t(q, -e_{-3000M}, \ell_{-1200M}\pm\pi) \neq \delta t(q, e_{-3000M}, \ell_{-1200M})$, since $\zeta=0$ is now at an apastron, i.e., our time-shift model (\texttt{tsGPR}) is not symmetric under the negative-eccentricity mapping.

\begin{figure}[thb!]
    \includegraphics{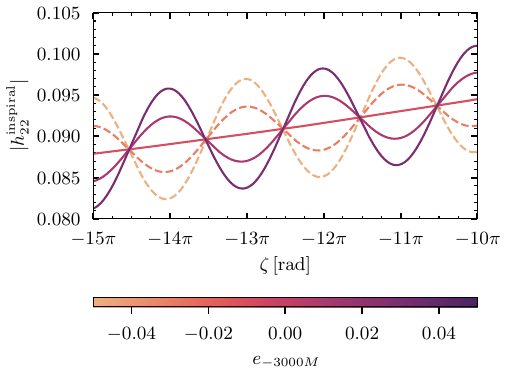}
    \caption{
        \WFModel evaluations of $|h_{22}|$ as a function of radial phase $\zeta$ at $q=2$ and $\ell_{-1200M}=\pi$ for five different $e_{-3000M} \in (-0.05, 0.05)$ for the inspiral segment. The colors of the lines correspond to the different $e_{-3000M}$ values as per the color bar, with the dashed lines indicating samples from the extended $e_{-3000M}<0$ region. For positive eccentricities, the periastron (apastron) passages occur at $\zeta=2n\pi\ (\zeta=(2n+1)\pi),\ n\in \mathbb{Z}$, and for negative eccentricities that behavior is reversed.} 
    \label{fig:ecc_extension_INSP}
\end{figure}

This increases the size of the eccentricity parameter subspace to $e_{-3000M} \in (-\delta e, 0.33)$, where $\delta e$ is the threshold up to which eccentricities are reflected about $0$. We find that 
$\delta e=0.08$ works well for our case (see App.~\ref{sec:thresholds} for more details). In Fig.~\ref{fig:ecc_extension_INSP}, we show the $|h^{\rm inspiral}_{22}|$ surrogate's evaluations for a few cases at fixed $q=2$ and $\ell_{-1200M}=\pi$ for five different values of $e_{-3000M}$ within the extended domain, two of which are negative eccentricities. We see that the periastron and apastron passages are reversed for negative eccentricities, with the $e_{-3000M}=0$ evaluation becoming non-oscillatory at this scale, which is consistent with the discussion above.

\begin{table}[thb!]
\centering
\caption{Empirical interpolation (EI) basis sizes for the inspiral and late-time segments of \WFModel $(\ell, m)$ modes.}
\begin{tabular}{c c c}
\hline
Data Piece\hspace{7pt}  & Inspiral & Late-time \\
            & EI Basis Size\hspace{7pt} & EI Basis Size \\
\hline

$t^{\mathrm{inspiral}}$ & 13 & N/A \\

$|h_{22}|$ & 12 & 25  \\
$\phi_{22}$ & 6 & 20 \\

$\Re [h^{\mathrm{C}}_{21}]$ & 10 & 5  \\
$\Im [h^{\mathrm{C}}_{21}]$ & 10 & 10 \\

$\Re [ h^{\mathrm{C}}_{20} ]$ & 10 & 24 \\

$\Re[h^{\mathrm{C}}_{33}]$ & 9 & 15  \\
$\Im[h^{\mathrm{C}}_{33}]$ & 14 & 12 \\

$\Re[h^{\mathrm{C}}_{32}]$ & 12 & 17  \\
$\Im[h^{\mathrm{C}}_{32}]$ & 11 & 20 \\

$\Re[h^{\mathrm{C}}_{31}]$ & 9 & 12  \\
$\Im[h^{\mathrm{C}}_{31}]$ & 10 & 14 \\

$\Im[h^{\mathrm{C}}_{30}]$ & 6 & 17 \\

$\Re[h^{\mathrm{C}}_{44}]$ & 11 & 22  \\
$\Im[h^{\mathrm{C}}_{44}]$ & 10 & 22 \\

$\Re[h^{\mathrm{C}}_{43}]$ & 13 & 10  \\
$\Im[h^{\mathrm{C}}_{43}]$ & 10 & 13 \\

$\Re[h^{\mathrm{C}}_{42}]$ & 6 & 20  \\
$\Im[h^{\mathrm{C}}_{42}]$ & 15 & 18 \\

$\Re[h^{\mathrm{C}}_{55}]$ & 7 & 18  \\
$\Im[h^{\mathrm{C}}_{55}]$ & 11 & 11 \\

$\Re[h^{\mathrm{C}}_{54}]$ & 6 & 20  \\
$\Im[h^{\mathrm{C}}_{54}]$ & 8 & 20 \\
\hline
\label{table:basis_tolerances}
\end{tabular}
\end{table}

\subsection{Modeling procedure}
\label{subsec:modeling_procedure}
Once we have data pieces in the radial-phase and time domains for the inspiral and late-time segments of the co-orbital frame waveform modes, we independently build surrogates using the surrogate algorithm described in Ref.~\cite{Field:2013cfa}.

For each data piece, we first construct a reduced basis~\cite{Field_2011} for the training data using singular value decomposition, which yields an orthonormal basis. 
For our dataset, the number of basis elements used for each data piece we model is listed in Table~\ref{table:basis_tolerances}. The basis size values are validated through visual inspection of the basis functions to ensure that they are not contaminated by noise (see Sec.~II~A~1 of Ref.~\cite{Ravishankar:2026akf}).
The larger basis sizes typically required for the late-time data pieces compared to the inspiral data pieces are expected, since the late-time data pieces are being modeled in the time domain, where we expect the data pieces to be less compressible, as is discussed in Sec.~\ref{subsubsection:insp_mrd_decomposition}.

Next, we construct an empirical interpolant~\cite{Barrault:2004,Maday:2009,Hesthaven:2014} in time and radial phase for the late-time and inspiral data pieces respectively, 
which selects a set of representative nodes in time (late-time) or radial phase (inspiral). The number of EI nodes is equal to the number of reduced-basis functions. Finally, we use the GPR setup described in Ref.~\cite{Varma:2018aht}, implemented in scikit-learn~\cite{scikit-learn}, to interpolate the values of the data pieces at the EI nodes across the three-dimensional parameter space. Though the training data in Fig.~\ref{fig:ParameterSpaceDuplicated} is labeled with the parameters $(q, e_{-3000M}, \ell_{-1200M})$, we actually use the natural logarithm of the mass ratio, $\log q$, as a GPR input following the choice in Ref.~\cite{Varma:2018aht}. Once trained, the GPR fits for each data piece can be evaluated at new parameter values within the range of the training set parameters, and the resulting node values are then recombined with the respective EI basis of each data piece to give an evaluation of that data piece at the desired parameter values. We also explored constructing the inspiral fits against local values of the time-dependent parameters at the EI nodes, which did not improve accuracy (see App.~\ref{sec:INSP_local_fits}).

\subsection{Surrogate evaluation}
\label{subsec:surrogate_evaluation}

For each mode, the inspiral and late-time segment data pieces are evaluated separately: the dominant $(2,2)$ mode is represented by its amplitude and phase, and the other modes by the real and/or imaginary components of $\hlmC$. The inspiral data pieces use uniformly spaced radial-phase samples spanning $\zeta \in [-24\pi,0]$ at $\Delta \zeta = 0.001$, while the late-time pieces use uniformly spaced time samples spanning $t\in[-1300M,75M]$ with spacing $\Delta t = 0.1M$.

Individually for each mode's segment, the GPR fits provide the empirical-interpolation node values, which are contracted with the corresponding basis functions to reconstruct each data piece on its own grid. Before interpolating the inspiral waveform pieces, we evaluate the inspiral time surrogate $t^{\rm inspiral}$ on the radial-phase grid and add the scalar time shift $\delta t$ given by the \texttt{tsGPR} fit,
\begin{align}
t'^{\rm inspiral}(\zeta;\mathbf{x})
    &= t^{\rm inspiral}(\zeta;\mathbf{x})+\delta t(\mathbf{x}),
\end{align}
where $\mathbf{x} = (\log q, e_{-3000M}, \ell_{-1200M})$. The inspiral $|h_{22}|$, $\phi_{22}$ and higher mode co-orbital components are interpolated onto a uniform time grid at the late-time spacing using not-a-knot cubic splines. The interpolated inspiral phase \(\phi_{22}^{\rm inspiral}\) is shifted to vanish at the beginning of the late-time domain, at $t=-1300M$; the late-time phase retains its trained convention. Each temporal piece is then independently converted to inertial-frame modes using Eq.~\eqref{Eq:AmpPhase_22} for the dominant mode and the inverse of Eq.~\eqref{Eq:coorb_frame} for the other modes, with the orbital phase defined by Eq.~\eqref{Eq:orb_phase}. Thus, all inspiral modes use the aligned inspiral phase, and all late-time modes use the late-time phase. The resulting complex inertial-frame modes are the inputs to stitching. 

Stitching first identifies the inspiral sample at the beginning of the late-time grid and checks that the remaining inspiral samples coincide with the corresponding late-time samples. This defines the full overlap, from $-1300M$ to the last interpolated inspiral sample. If this overlap contains \(N_{\rm overlap}\) samples, the transition is centered on its middle half by sample count. Let $\tau$ denote time on the common uniform grid shared by the interpolated inspiral and late-time segments, so that $\tau^{\rm overlap}_j$ is the time of the $j$-th overlap sample. With overlap indices starting at zero, the number of blending samples, the first blending index, the endpoints and the center are
\begin{align}
N_{\rm blend} &= \left\lfloor\frac{N_{\rm overlap}}{2}\right\rfloor, \\
j_a &= \left\lfloor\frac{N_{\rm overlap}-N_{\rm blend}}{2}\right\rfloor, \\
\tau_a &= \tau^{\rm overlap}_{j_a}, \qquad
\tau_b = \tau^{\rm overlap}_{j_a+N_{\rm blend}-1}, \\
\tau_c &= \frac{\tau_a+\tau_b}{2}.
\end{align}
Here $\lfloor x\rfloor$ denotes the floor function, which returns the largest integer less than or equal to $x$.
The center and width therefore depend on the evaluated inspiral time map and its fitted shift. The same complementary Planck weights,
\begin{align}
z(\tau) &= \frac{\tau-\tau_a}{\tau_b-\tau_a}, \\
w(\tau) &=
\begin{cases}
0, & \tau\leq\tau_a, \\
\displaystyle\left[1+e^{\!\left(\frac{1}{z(\tau)}
    -\frac{1}{1-z(\tau)}\right)}\right]^{-1},
    & \tau_a<\tau<\tau_b, \\
1, & \tau\geq\tau_b,
\end{cases} \\
w^{\text{late-time}}(\tau) &= w(\tau), \\
w^{\rm inspiral}(\tau) &= 1-w(\tau) \,,
\end{align}
are applied to every inertial-frame mode giving:
\begin{equation}
\begin{aligned}
\hlm (\tau) &=
    w^{\rm inspiral}(\tau)\hlm^{\rm inspiral}(\tau) \\
    &\quad+w^{\text{late-time}}(\tau)\hlm^{\text{late-time}}(\tau).
\end{aligned}
\label{eq:stitched_waveform}
\end{equation}
The final output therefore retains the inspiral surrogate evaluation before the transition, is a weighted combination of the inspiral and late-time surrogates within the overlap region, and is the late-time surrogate's evaluation after it.
If an alternative time grid is requested for the output, the stitched complex modes are interpolated onto that grid using cubic splines.
After stitching the twelve stored $m\geq0$ modes, \WFModel supplies the $m<0$ modes using the equatorial-symmetry relation for aligned-spin systems in Eq.~\eqref{Eq:equatorial_symmetry}.

Following the prescription in Sec.IV-A Ref.~\cite{Ravishankar:2026akf}, we assessed waveform smoothness across the stitching region for validation set surrogate evaluations for the $168$ NR waveforms. Real and imaginary components were analyzed separately for all 22 signed modes returned by the model, and we found that the smoothness measure had identical distributions between the NR and surrogate waveforms.

\section{Results}
\label{sec:results}

\begin{figure*}[thb!] %
      \includegraphics{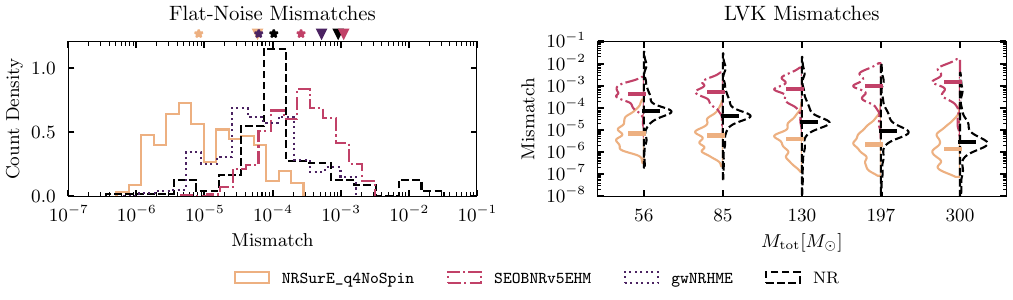}
      \caption{
            Mismatch histograms for \WFModel validation-set evaluations  and NR resolution errors. \textbf{Left:} The orange histogram corresponds to the flat-noise mismatches from \WFModel's 20-fold cross-validation (median: $8.13 \times 10^{-6}$), the magenta dash-dot histogram corresponds to \SEOB~\cite{Gamboa:2024hli} (median: $2.62 \times 10^{-4}$), the violet dotted histogram to \WFModelgwNRHME~\cite{Islam:2026blk} (median: $6.27 \times 10^{-5}$), and the black dashed histogram corresponds to the NR resolution error (median: $1.04 \times 10^{-4}$). The validation errors are less than or comparable to the NR resolution errors, indicating that our model is comparable in accuracy to the NR simulations themselves. \textbf{Right:} Mismatches as a function of total mass, computed using the Advanced LIGO design sensitivity noise curve. Additionally, the short horizontal bar markers correspond to the median mismatch. At all total masses, the median validation mismatches are lower than the NR resolution errors, indicating the validity of our model across this total mass range.}
      \label{fig:mismatches_sur_ligo_combined}
\end{figure*}

\subsection{Surrogate errors}
\label{subsec:surrogate_errors}

In order to estimate the difference between two waveforms, $\h_1$ and $\h_2$, we use the mismatch, defined via the frequency-domain inner product
\begin{gather}
\left<\h_1, \h_2\right> = 4 \Re
    \int_{f_{\mathrm{min}}}^{f_{\mathrm{max}}}
    \frac{\tilde{\h}_1 (f) \tilde{\h}_2^* (f) }{S_n (f)} df \,,
\label{Eq:freq_domain_Mismatch}
\end{gather}
as
\begin{gather}
\mathcal{MM} = 1 - \max \frac{\left<\h_1, \h_2\right>}{\sqrt{\left<\h_1, \h_1\right>\left<\h_2, \h_2\right>}},
\label{Eq:freq_domain_mismatch_def}
\end{gather}
where the maximization is over shifts in time, polarization angle, and initial orbital phase (see App.~D of Ref.~\cite{Blackman:2017dfb}), $\tilde{\h}(f)$ indicates the Fourier transform of the complex strain
$\h(t)$, $*$ indicates a complex conjugation, $\Re$ indicates the real part, and $S_n(f)$ is the one-sided power spectral density of a GW detector. We taper the time-domain waveform using a Planck window~\cite{McKechan:2010kp}, and then zero-pad to the nearest power of two.  We further zero-pad the waveform to increase the length by a factor of eight before performing the Fourier transform. The tapering at the start of the waveform is done over $1.5$ cycles of the $(2,2)$ mode. The tapering at the end is done over the last $20M$. Note that our model contains times up to $75M$ after the peak of the waveform amplitude, and the signal has essentially died down by the last $20M$. 
We compute mismatches across all models we compare to NR. An artifact of modeling a fixed number of cycles in the inspiral segment is that the length of the surrogate waveforms is different for each parameter. Therefore, when computing mismatches, all waveforms are restricted to a common interval that starts at the later of the surrogate's start time and $t=-7000M$.
We also use the same interval for computing mismatches between NR and a few semi-analytic models, namely \SEOB~\cite{Gamboa:2024hli} and \WFModelgwNRHME~\cite{Islam:2026blk}, to ensure that for a given set of parameters, the same interval is used across all model comparisons. We do not compare our model to \texttt{SEOBNRv6EHM}~\cite{Gamboa:2026jht} since this model is not public at the time of this paper.

We conduct a 20-fold cross-validation study and compute the mismatches for validation set waveforms at several points uniformly distributed on the sky in the source frame. The angular sampling used seven polar nodes uniformly spaced in the cosine of the polar angle and five equally spaced azimuths; equatorial symmetry reduced the calculation to $16$ evaluated directions, yielding $27$ full-sky mismatch values. We use all available modes of a given waveform model.

Given that the surrogate is trained directly on the NR simulations, we can use the intrinsic parameters $(q, e_{-3000M}, \ell_{-1200M})$ extracted from each simulation when evaluating the model for the cross-validation study. However, \SEOB uses an alternative parameterization, and so finding the input parameters at which to evaluate the model is less straightforward. We follow the procedure of Ref.~\cite{Gamboa:2024hli}, and select the parameters that minimize the mismatch between \SEOB and the NR simulation over a grid of $(e_0, \langle M\Omega\rangle_t)$, where $e_0$ and $\langle M\Omega\rangle_t$ are \SEOB{}'s initial eccentricity and orbit-averaged orbital frequency. This additional optimization allows for a potential reduction in the model's error at the cost of incurring a bias in the recovered parameters.
\footnote{The minimized mismatch obtained from this procedure is closely related to the ``fitting factor''~\cite{Apostolatos:1995pj}, which represents how well a model can reproduce a given signal when allowing for an optimization over its input parameters.}

The model \WFModelgwNRHME generates higher-order modes for waveforms from BBH systems with eccentricity using the dominant $(2,2)$ mode of that system~\cite{Islam:2026blk}. Here, for all simulations in the dataset, we utilize the $(2,2)$ mode evaluations of \WFModel, while ensuring that these correspond to the validation set evaluations, to generate the higher-order modes using \WFModelgwNRHME. The higher-order modes we generate using \WFModelgwNRHME are $(2,\pm1),(3,\pm3),(3,\pm2),(3,\pm1),(4,\pm4),(4,\pm3), (4,\pm2),$ and $(5,\pm5)$. These are then used to compute the mismatches between the resulting waveform and the NR waveform at the same set of $27$ source-frame sky locations.

\begin{figure*}[thb!] %
      \includegraphics{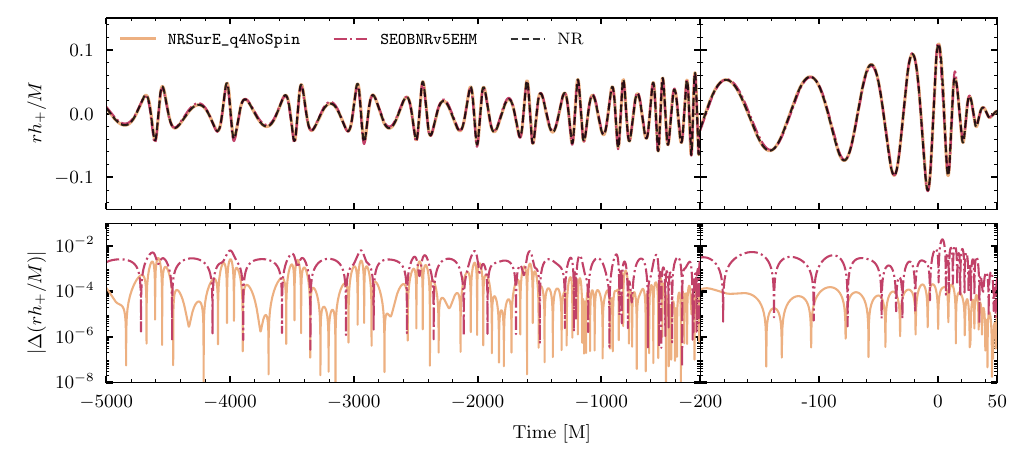}
      \caption{
        \WFModel validation set evaluation of $r h_{+}/M$ corresponding to the highest mismatch in the left panel of Fig.~\ref{fig:mismatches_sur_ligo_combined} (orange) and the corresponding NR waveform from the dataset (dashed-black). 
        The surrogate's prediction is visually indistinguishable from the NR waveform, with a mismatch of $2.84 \times 10^{-4}$, demonstrating that the surrogate faithfully reproduces the underlying NR waveform even in the worst-case scenario. For comparison, the best-matching \SEOB waveform for the same NR simulation has a mismatch of $2.12 \times 10^{-3}$. This waveform has parameters $q=1.0$, $e_{-3000M}=0.33$, and $\ell_{-1200M}=1.98\pi$, placing it near a corner of the parameter space where we expect a slight dip in model accuracy. The source-frame sky angles are $\iota=\frac{\pi}{2}$ and $\varphi_0=0$.}
      \label{fig:worst_case_wf}
\end{figure*}

Figure~\ref{fig:mismatches_sur_ligo_combined} contains histograms of \WFModel validation set mismatches, NR resolution errors and mismatches for \SEOB and \WFModelgwNRHME. The validation set mismatches act as an estimate for out-of-sample errors for the surrogate, 
and the NR error is the optimized mismatch computed between the two highest resolutions of the NR simulations available for each waveform in the dataset, which acts as a conservative estimate for the numerical error in the NR simulations themselves. In the left plot, the orange histogram for \WFModel corresponds to the flat-noise mismatches ($S_n(f)=1$ in Eq.~\eqref{Eq:freq_domain_Mismatch}) (median: $8.13 \times 10^{-6}$), the black dashed histogram corresponds to the NR resolution error (median: $1.04 \times 10^{-4}$), the magenta dash-dot histogram corresponds to \SEOB (median: $2.62 \times 10^{-4}$) and the violet dotted histogram corresponds to \WFModelgwNRHME (median: $6.27 \times 10^{-5}$). Note that we only utilize \WFModelgwNRHME to generate the higher-order modes, and utilize the $(2,2)$ mode from \WFModel for the errors. Therefore, the \WFModelgwNRHME mismatches here only quantify the error from the different way of modeling the higher-order modes\footnote{This is \textit{not} the default setting in the \WFModelgwNRHME implementation in \texttt{gwModels}~\cite{Islam:2026blk}, which by default returns a modified version of the $(2,2)$ mode.}. In the right plot, the mismatches are plotted as a function of total mass, which are computed using the Advanced LIGO design sensitivity noise curve. Additionally, the short horizontal bar markers
correspond to the median mismatch. At all total masses, the median validation mismatches are lower than the NR resolution errors. Since the validation set mismatches are consistently less than or comparable to the NR resolution errors, our model is comparable in accuracy to the underlying NR simulations themselves.
Figure~\ref{fig:worst_case_wf} compares the \WFModel waveform $r h_{+}/M$ from the validation set with the largest mismatch in the left panel of Fig.~\ref{fig:mismatches_sur_ligo_combined} against the corresponding NR waveform. The surrogate's prediction for the waveform is visually indistinguishable from the NR waveform, corresponding to a mismatch of $2.84 \times 10^{-4}$, indicating that the surrogate is able to faithfully reproduce the underlying NR waveform even for the worst-case scenario. The parameters for this waveform are $q=1.0$, $e_{-3000M}=0.33$, and $\ell_{-1200M}=1.98\pi$, which happens to be very close to a corner in the parameter space, where we expect reduced accuracy. The source-frame sky angles are $\iota=\frac{\pi}{2}$ and $\varphi_0=0$. We also plot the best-matching \SEOB waveform for the same NR simulation, which has a mismatch of $2.12 \times 10^{-3}$, roughly an order of magnitude larger than the surrogate's mismatch.

\begin{figure*}[thb!] %
      \includegraphics{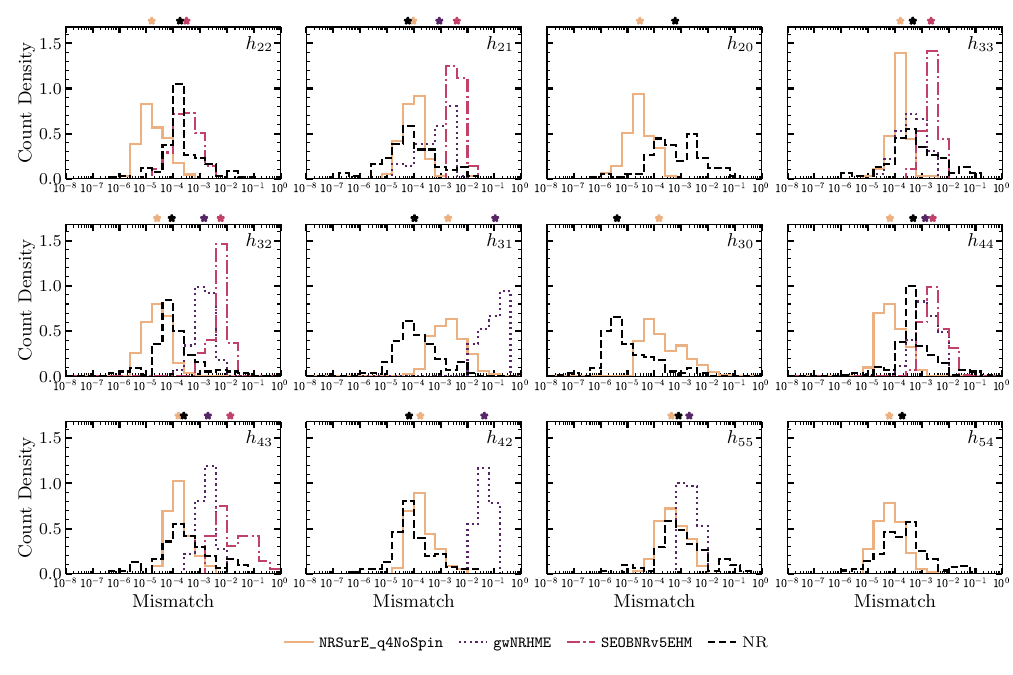}
      \caption{Histograms of time-domain mismatches (see Eq.~\eqref{Eq:time_dom_inner_product}) for \WFModel's evaluations for individual modes (solid orange), and corresponding NR errors (dashed black), compared with mismatches for modes modeled by \WFModelgwNRHME (dotted violet) and \SEOB (dash-dot magenta). Each panel shows the mode indicated in the top right corner. The $(2,2)$ panel omits \WFModelgwNRHME, since we configure \href{https://github.com/tousifislam/gwModels}{\texttt{gwModels}}~\cite{Islam:2026blk} to return its input $(2,2)$ mode unchanged, which here is \WFModel's $(2,2)$ mode. Mismatches use normalized, flat-noise overlaps of the complex waveforms over their common time interval. Stars above each panel mark the median with colors matching the corresponding distributions. We find that the surrogate's mismatches are consistently lower than or comparable to the NR resolution errors for most modes. For the few modes where the NR resolution errors are lower than the surrogate's mismatches, the surrogate still has lower errors compared to \SEOB and/or \WFModelgwNRHME if they output that mode.
      This indicates that the surrogate is able to faithfully reproduce the underlying NR waveform for most modes. 
      The missing histograms for \SEOB and \WFModelgwNRHME in some panels are due to those modes not being included in the models.}
      \label{fig:mismatch_per_mode}
\end{figure*}

Figure~\ref{fig:mismatch_per_mode} contains histograms of time-domain mismatches defined as,
\begin{gather}
\mathcal{MM}_{\rm t}
= 1 - \frac{\left\langle \h_1, \h_2 \right\rangle_{\rm time}}
{\sqrt{\left\langle \h_1, \h_1 \right\rangle_{\rm time}
\left\langle \h_2, \h_2 \right\rangle_{\rm time}}}
\label{Eq:time_dom_mismatch} \\
\text{where}\quad
\left\langle \h_1, \h_2 \right\rangle_{\rm time}
= \left| \int_{t_{\mathrm{min}}}^{t_{\mathrm{max}}}
\h_1(t)\h_2^*(t)\,dt \right|,
\label{Eq:time_dom_inner_product}
\end{gather}
for \WFModel's evaluations for individual modes, and corresponding NR errors, compared with mismatches for modes modeled by \WFModelgwNRHME and \SEOB, for all available modes. We find that the surrogate's mismatches are consistently lower than the NR resolution errors for most modes, indicating that the surrogate is able to faithfully reproduce the underlying NR waveform for them. 
The surrogate is also more accurate than \SEOB and \WFModelgwNRHME, which have higher mismatches for every mode they include.

\begin{figure*}[thb!] %
      \includegraphics{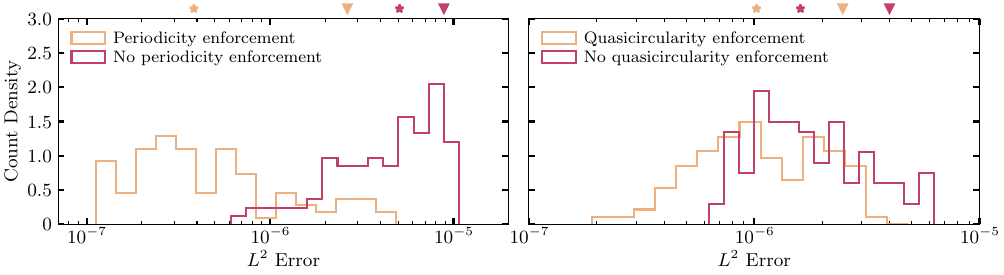}
      \caption{
        Error histograms for $L^{2}$ errors quantifying the quasicircular limit and periodicity. \textbf{Left:} The orange (maroon) histogram corresponds to the $L^{2}$  errors between $\ell_{-1200M}=0$ and $\ell_{-1200M}=2\pi$ for $1000$ randomly sampled points in the $q$--$e_{-3000M}$ subspace, for a model built with (without) duplicated mean anomaly samples. The median $L^{2}$  error reduces from $5.08 \times 10^{-6}$ to $3.84 \times 10^{-7}$, indicating that the mean anomaly duplication allows \WFModel to better learn the periodic nature at the $\ell_{-1200M}$ boundaries. \textbf{Right:} The orange (maroon) histogram corresponds to the $L^{2}$  errors between \WFModel and \WFModelQC for $1000$ randomly sampled points in the $q$--$\ell_{-1200M}$ subspace at $e_{-3000M}=0$, for a model built with (without) negative eccentricity samples. The median $L^{2}$  error reduces from $1.60 \times 10^{-6}$ to $1.02\times 10^{-6}$, indicating that the negative eccentricity extension allows \WFModel to better reproduce quasicircular waveforms in the limit of $e_{-3000M}=0$.}
      \label{fig:l2error_sur_boundaries}
\end{figure*}

\subsection{Evaluation cost}
\label{subsec:evaluation_cost}

\begin{figure}[thb!] %
      \includegraphics{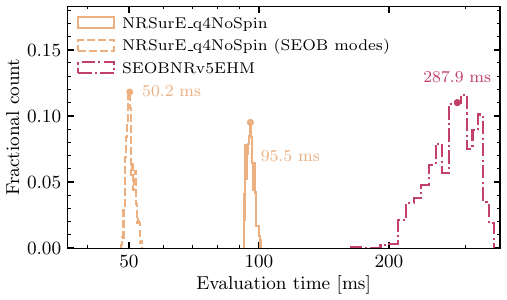}
      \caption{Distributions of waveform evaluation times at $1000$ parameter points for the surrogate with its full set of $22$ signed modes (solid orange), restricted to the $12$ signed modes available in \SEOB (dashed orange), and \SEOB (dash-dotted magenta). Evaluations use a sampling interval of $\Delta t=0.1M$. 
       Details of the timing test are listed in Sec.~\ref{subsec:evaluation_cost}. Colored markers and labels indicate the median across parameter points: $95.5$, $50.2$, and $287.9$ ms, respectively for \WFModel, \WFModel for the common \SEOB mode set, and \SEOB. We find that for a common set of $12$ \SEOB modes, the surrogate evaluation is faster by a factor of $\approx6$.
      The surrogate evaluation for a bigger mode set of 22 modes is a factor of $\approx 3$ faster than the $12$-mode \SEOB evaluation.}
      \label{fig:timing}
\end{figure}

We measured waveform-generation costs at $1000$ fixed parameter points drawn using a randomized Latin-hypercube sampling over mass ratios in \([1,4]\), surrogate input eccentricities in \([0,0.33)\), and mean anomalies in \([0,2\pi)\), with both spins set to zero. All measurements were performed sequentially in a single Slurm allocation on an exclusively reserved Intel Xeon Platinum 8352Y node, using a single CPU core and a single thread. Three configurations were timed: the full surrogate returning 22 signed modes (see Sec.~\ref{sec:introduction} for the list of modes), the surrogate restricted to the 12 signed modes shared with \SEOB, and \SEOB returning those same 12 modes, \((2,\pm2),(2,\pm1),(3,\pm3),(3,\pm2),(4,\pm4),(4,\pm3)\). Each configuration received 25 untimed warm-up calls, followed by five sweeps over the same $1000$ points, using identical randomized sweep orders across configurations. Individual calls were timed and recorded separately. Each configuration therefore contributed $5000$ timed calls at $1000$ distinct parameter points. Batch costs were obtained by summing the $1000$ call times in each sweep and reporting their mean and sample standard deviation across the five sweeps.

The surrogate returned its complete parameter-dependent waveform on its native grid, with temporal spacing \(0.1M\). 
After the surrogate timing stages, an untimed pass regenerated the dominant mode at each parameter point and used the \texttt{AmplitudeFits} method in \texttt{gw\_eccentricity} to measure eccentricity, mean anomaly and orbit-averaged GW frequency. \SEOB initial conditions were taken at the earliest time at which the orbit-averaged frequency was defined: the mass ratio was retained, and the frequency, eccentricity and mean anomaly were evaluated at that same time. This measured eccentricity was supplied directly as the \SEOB input, and the measured mean anomaly was passed as the relativistic anomaly to \texttt{pyseobnr}. This was done to ensure that the models are being evaluated at the same parameters, and that \SEOB was not penalized in timing by forcing it to output substantially longer waveforms compared to the surrogate for a similar set of parameters. With this procedure, all the \SEOB waveforms were slightly shorter than the surrogate waveforms by $5\%$ on average, with a maximum difference of $10\%$. 

Figure~\ref{fig:timing} shows the per-point timing distributions for the aforementioned three configurations. For a common set of $12$ \SEOB modes, the surrogate evaluation is faster by a factor of $\approx6$, with the median evaluation time of $50.2$ ms for the surrogate and $287.9$ ms for \SEOB. The surrogate evaluation for a bigger mode set of 22 modes is a factor of $\approx 3$ faster than the $12$-mode \SEOB evaluation, with a median evaluation time of $95.5$ ms for the surrogate. 

\subsection{Quasicircular limit and mean-anomaly periodicity}
\label{subsec:qc_limit_and_periodicity}

The error metric used to quantify performance here is the $L^{2}$ error over all modeled modes, which is defined as,
\begin{align}
    L^{2} \text{ Error} [h, \bar h] = \sum_{\ell,m} \frac{\int_{t_0}^{t_f} |h_{\ell m}(t) - \bar h_{\ell m}(t)|^2 dt}{ \int_{t_0}^{t_f} |h_{\ell m}(t)|^{2}dt}.
\label{eq:l2error}
\end{align}
We choose a different error metric here than the mismatch used in Sec.~\ref{subsec:surrogate_errors} since we require a less computationally expensive objective function to set optimal threshold values for the mean anomaly duplication and negative eccentricity extension of the parameter space (see Fig.~\ref{fig:negEccExt_meanAnoPer_thresholds}).

To test the periodicity of \WFModel, we randomly sample $1000$ points in the $q$--$e_{-3000M}$ subspace, and compute $L^2$ errors between $\ell_{-1200M}=0$ and $\ell_{-1200M}=2\pi$ for a model built with and without duplicated samples beyond the regular $[0, 2\pi)$ domain, as described in Sec.~\ref{subsubsection:periodicity}. The $L^{2}$ errors are plotted in the left panel of Fig.~\ref{fig:l2error_sur_boundaries}, in which we find the median error reduces from $5.08 \times 10^{-6}$ to $3.84 \times 10^{-7}$, in addition to the orange histogram lying visibly to the left of the maroon histogram. This indicates that \WFModel better learns the periodic behavior at the $\ell_{-1200M}$ boundaries with mean-anomaly duplication.

Similarly, to test the quasicircular limit of \WFModel, we randomly sample $1000$ points in the $q$--$\ell_{-1200M}$ subspace at $e_{-3000M}=0$, and compute $L^2$ error against \WFModelQC for a model built with and without negative eccentricity samples as described in Sec.~\ref{subsubsection:quasicircularity}. \WFModelQC evaluation is truncated to match the length of the \WFModel evaluation for a given set of parameters for the $L^2$ error computation. The $L^{2}$ errors are plotted in the right panel of Fig.~\ref{fig:l2error_sur_boundaries}, in which we find the median error reduces from $1.60 \times 10^{-6}$ to $1.02 \times 10^{-6}$, in addition to the orange histogram lying visibly to the left of the maroon histogram. This indicates that \WFModel is able to better reproduce quasicircular waveforms in the limit of $e_{-3000M}=0$ with the negative eccentricity extension of the parameter space.

\subsection{Extrapolation ability}
\label{subsec:extrapolation_ability}

\begin{figure}[tb!]
      \includegraphics{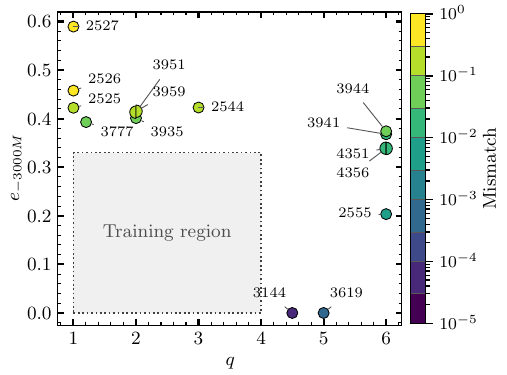}
      \caption{Extrapolation performance for $15$ nonspinning NR simulations from the SXS catalog~\cite{Scheel:2025jct} outside \WFModel's training region, shown in the mass-ratio--eccentricity plane. The shaded rectangle bounded by the dotted line denotes the surrogate's training region, $1 \leq q \leq 4$ and $0 \leq e_{-3000M} < 0.33$. Point colors indicate the median flat-noise mismatch between surrogate and NR waveforms over $27$ sky locations, with mismatches optimized over time, orbital phase, and polarization. Comparisons use the common waveform interval, starting no earlier than $7000M$ before merger. 
      Labels next to markers are the SXS identifiers for the simulations, and complementary half-markers distinguish nearly coincident simulations. We find that the extrapolation in the $q$-direction at low eccentricities is comparatively well behaved, with mismatches below $10^{-4}$ for $q \leq 5$ and $e_{-3000M} < 0.1$. The extrapolation in the $e_{-3000M}$-direction is less well behaved, with mismatches exceeding $10^{-3}$ for $e_{-3000M} > 0.2$ and $q\approx 6$. At any higher eccentricities, the mismatches are above $10^{-1}$ even for $q\in[1, 4]$, indicating that the model is not reliable for extrapolation in this region of parameter space. 
      }
      \label{fig:extrapolation}
\end{figure}

We assessed the model's extrapolation against a selected set of $15$ NR waveforms in the SXS catalog~\cite{Scheel:2025jct} with mass ratios $q > 4$ or eccentricities $e_{-3000M} > 0.33$. We computed flat-noise mismatches optimized over relative time, orbital phase and polarization across $27$ sky locations following the choice in Sec.~\ref{subsec:surrogate_errors}. In Fig.~\ref{fig:extrapolation}, we plot the median of these $27$ mismatches for each of the $15$ cases as the color of the marker, with the horizontal axis showing the mass ratio $q$ and the vertical axis showing the eccentricity $e_{-3000M}$ of the corresponding NR simulation.

We find that the extrapolation in the $q$-direction at low eccentricities is comparatively well behaved, with mismatches below $10^{-4}$ for $q \leq 5$ and $e_{-3000M} < 0.1$. The extrapolation in the $e_{-3000M}$-direction is less well behaved, with mismatches exceeding $10^{-3}$ for $e_{-3000M} > 0.2$ and $q\approx 6$. At any higher eccentricities, the mismatches are above $10^{-1}$ even for $q\in[1, 4]$, indicating that the model is not reliable for extrapolation in this region of parameter space. This behavior is to be expected since the model was built using GPR fits, which are known to be poor at extrapolation. Additionally, we are yet to verify whether the generation of the radial phase using Eqs.~\eqref{eq:PNQK} is valid for considerably higher eccentricities, which may also contribute to the poor extrapolation performance in the $e_{-3000M}$-direction. We conclude that \WFModel is not reliable for extrapolation beyond its training domain, and we recommend that it be used only within the parameter space defined in Sec.~\ref{sec:introduction}. 
\section{Conclusion and Future Work}
\label{sec:conclusion}

We presented \WFModel, a waveform model that includes the modes $(\ell,m)=(2,2)$, $(2,1)$, $(2,0)$, $(3,3)$, $(3,2)$, $(3,1)$, $(3,0)$, $(4,4)$, $(4,3)$, $(4,2)$, $(5,5)$, and $(5,4)$, and their $m<0$ counterparts. This work extends the radial-phase framework developed for \WFModelQuad~\cite{Nee:2025nmh} to higher modes, including $m=0$, and improves the accuracy of the dominant $(2,2)$ mode.
The model is valid for nonspinning, unequal-mass eccentric binaries with $q\in[1,4]$, $e_{-3000M}\in[0,0.33)$, $\ell_{-1200M}\in[0,2\pi)$, and durations covering the full LVK frequency band for BBHs with total mass $M>56\,M_\odot$. The lower limit for total mass is a conservative estimate obtained from the orbit-averaged frequency of the binary at the start time of the waveform evaluation, which is defined as the time when the $(2,2)$ mode enters the LIGO frequency band at $20\,$Hz.
The model was trained on $168$ NR simulations generated by the SXS Collaboration using \texttt{SpEC}~\cite{Scheel:2025jct}. We modeled the waveform modes in the co-orbital frame as functions of radial phase $\zeta$ for the inspiral segment and of time for the late-time segment.
We also improved the stitching of the inspiral and late-time waveforms by modeling the inspiral time shift with a GPR fit, replacing the approximate time-shift prescription used in Ref.~\cite{Nee:2025nmh}.

The model's accuracy was assessed using 20-fold cross-validation with a flat noise spectrum, finding a maximum mismatch of $2.84\times10^{-4}$ and a median mismatch of $8.13\times10^{-6}$ across the parameter space. We also computed validation mismatches as a function of $M$ using the Advanced LIGO design sensitivity curve. The median mismatches are consistently lower than the NR resolution errors and are always below $10^{-5}$. These results indicate that the model is comparable in accuracy to the NR simulations themselves. With a novel extension of the parameter space to negative eccentricities which places the quasicircular limit inside the training region, the model also faithfully reproduces quasicircular waveforms in the limit $e_{-3000M}=0$ as accurately as state-of-the-art quasicircular waveform models like \WFModelQC. Extending the mean anomaly parameter space beyond the boundaries at $\ell_{-1200M}=0$ and $\ell_{-1200M}=2\pi$ allows the model to capture the periodic behavior across these boundaries.
\WFModel will be made publicly available through the \texttt{gwsurrogate} package~\cite{gwsurrogate}.

Combined with the remnant (\texttt{NRSurE\_q4NoSpin\_Remnant}) and eccentricity-dynamics (\texttt{NRSurE\_q4NoSpin\_Dynamics}) surrogates of Ref.~\cite{Ravichandran:2026iec}, \WFModel provides a suite of NR-based models for the gravitational waveforms, inspiral evolution of eccentricity and mean anomaly, and remnant mass, spin, and recoil of nonspinning eccentric BBH mergers. These models are defined over a common set of binary parameters within the models' shared domain of validity.

\begin{acknowledgments}
K.M. is supported by NASA through the NASA Hubble Fellowship grant \#HST-HF2-51562.001-A awarded by the Space Telescope Science Institute, which is operated by the Association of Universities for Research in Astronomy, Incorporated, under NASA contract NAS5-26555, the National Science Foundation under Grants No. PHY-2407742, No. PHY-2207342, and No. OAC-2209655, and by the Sherman Fairchild Foundation.
V.V.~acknowledges support from NSF Grant No. PHY-2309301.
S.F.\ acknowledges support from NSF Grants No. AST-2407454 and PHY-2608368.
A.R.B is supported by the Veni research programme which is (partly) financed by the Dutch Research Council (NWO) under the grant VI.Veni.222.396; acknowledges support from the Spanish Agencia Estatal de Investigación grant PID2024-157460NA-I00; and the Spanish Ministerio de Ciencia, Innovación y Universidades (Beatriz Galindo, BG23/00056), co-financed by UIB.
P.K. acknowledges support of the Department of Atomic Energy, Government of India, under project nos. RTI4019 and RTI4013.
H.\,R.\,R.\@ acknowledges financial support provided under the European Union’s H2020 ERC Advanced Grant ``Black holes: gravitational engines of discovery'' grant agreement no.\@ Gravitas-101052587. Views and opinions expressed are, however, those of the authors only and do not necessarily reflect those of the European Union or the European Research Council. Neither the European Union nor the granting authority can be held responsible for them.
This work was partly supported by UMass Dartmouth's Marine and Undersea Technology (MUST) research program funded by the Office of Naval Research (ONR) under grant No.\ N00014-23-1-2141.
This work was supported in part by the Sherman Fairchild Foundation, by NSF Grants PHY-2309211, PHY-2309231, PHY-2607927, OAC-2513339, and NASA award 80NSSC26K0340 at Caltech.
This work was supported in part by the Sherman Fairchild Foundation; by NSF Grants PHY-2407742,
PHY-2308615, PHY-2607486, OAC-2513338, and NASA award 80NSSC26K0340 at Cornell
A.C. acknowledges support from PHY-2208014, AST-2219109, Nicholas and Lee Begovich, and the Dan Black Family Trust.
This material is based upon work supported by NSF's LIGO Laboratory which is a major facility fully funded by the NSF.
K.M. acknowledges the use of GPT-Astra Ultra, A.R. acknowledges the use of Claude Opus 5.5 to assist with plotting scripts and grammar refinement. The agent operated under human supervision throughout. The authors critically evaluated all generated outputs and take full responsibility for the accuracy and integrity of the final manuscript.
The computations presented here were conducted in the Resnick High Performance Computing Center, a facility supported by Resnick Sustainability Institute at the California Institute of Technology. This work used Expanse at San Diego Supercomputer Center~\cite{Expanse}, Stampede 2 at Texas Advanced Computing Center, through allocation PHY990002 from the Advanced Cyberinfrastructure Coordination Ecosystem: Services \& Support (ACCESS) program, which is supported by U.S. National Science Foundation grants \#2138259, \#2138286, \#2138307, \#2137603, and \#2138296~\cite{NsfAccess}. The authors acknowledge the Texas Advanced Computing Center (TACC) at The University of Texas at Austin for providing computational resources that have contributed to the research results reported within this paper. URL:~\url{http://www.tacc.utexas.edu}. This work used the Extreme Science and Engineering Discovery Environment (XSEDE), which is supported by National Science Foundation grant number ACI-1548562. Specifically, it used the Bridges-2 system, which is supported by NSF award number ACI-1928147, at the Pittsburgh Supercomputing Center (PSC). Computations were performed on the Urania cluster at the Max Planck Computing and Data Facility.
\end{acknowledgments}

\section*{References}
\bibliography{References}

\appendix
\section{Thresholds for eccentricity and mean anomaly extensions}
\label{sec:thresholds}
Since we use GPR to model the data pieces, the evaluation of the fits scales as $\mathcal{O}(N)$,
where $N$ is the training set size\footnote{GPR training scales as $\mathcal{O}(N^3)$, evaluation of the GPR mean scales as $\mathcal{O}(N)$ which is the GPR's prediction, and evaluation of the kernel scales as $\mathcal{O}(N^2)$.}. Therefore, duplicating data across the mean anomaly and eccentricity boundaries increases the evaluation cost of the surrogate. For this reason, we need to carefully choose thresholds for the eccentricity ($\delta e$) and mean anomaly ($\delta \ell$) extensions to get the desired performance, while not increasing the computational cost too much. The motivation for these extensions and their efficacy are discussed in Secs.~\ref{subsubsection:periodicity}, \ref{subsubsection:quasicircularity}, and \ref{subsec:qc_limit_and_periodicity}.

\begin{figure}[thb!] %
    \includegraphics[width=\linewidth]{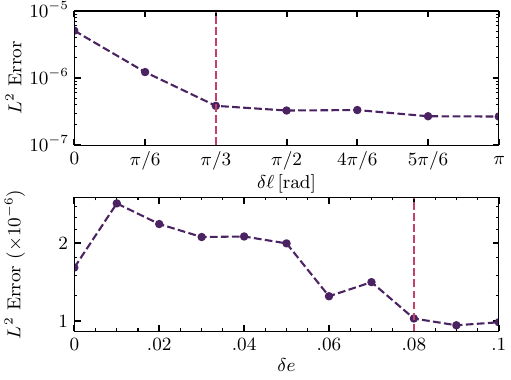}
      \caption{
        Median $L^{2}$ errors for varying thresholds for the mean anomaly (top) and eccentricity (bottom) extensions for periodicity and quasicircularity respectively. The median $L^{2}$ error decreases with increasing $\delta \ell$ and $\delta e$, but saturates at $\delta \ell=\frac{\pi}{3}$ and $\delta e=0.08$.}
      \label{fig:negEccExt_meanAnoPer_thresholds}
\end{figure}

To find the optimal thresholds, we build a series of surrogates with varying thresholds for the eccentricity and mean anomaly extensions, and check the median $L^{2}$ error value (Eq.~\eqref{eq:l2error}) over a test set. We first vary $\delta \ell$ with $\delta e=0$, and then vary $\delta e$ with $\delta \ell$ fixed at its optimal value.

For mean anomaly, the $\delta \ell$ was varied between $0$ and $\pi$, and surrogates were built for each $\delta \ell$. For each surrogate, we randomly sampled $1000$ points in the $(q, e_{-3000M}) \in [1, 4]\times[0, 0.33)$ subspace and computed the $L^{2}$ error [Eq.~\eqref{eq:l2error}] between surrogate evaluations at $\ell_{-1200M}=0$ and $\ell_{-1200M}=2\pi$. The median of these $L^{2}$ errors was used as the error metric for that surrogate. The results of doing this are plotted in Fig.~\ref{fig:negEccExt_meanAnoPer_thresholds}, where we find that the median error metric value decreases with increasing $\delta \ell$, but saturates at $\delta \ell=\frac{\pi}{3}$.

For eccentricity, the $\delta e$ was varied between $0$ and $0.1$, and surrogates were built for each $\delta e$. For each surrogate, we randomly sampled $1000$ points in the $(q, \ell_{-1200M}) \in [1, 4]\times[0, 2\pi)$ subspace and computed the $L^{2}$ error [Eq.~\eqref{eq:l2error}] between surrogate evaluations at $e_{-3000M}=0$ and \WFModelQC~\cite{Varma:2018mmi}. The median of these $L^{2}$ errors was used as the error metric for that surrogate. The results of doing this are plotted in Fig.~\ref{fig:negEccExt_meanAnoPer_thresholds}. We find that the median error metric value decreases with increasing $\delta e$, but saturates at $\delta e=0.08$.

\section{Improvement from using a GPR fit to stitch the inspiral and late-time waveforms}
\label{sec:improvement_gpr_stitch}

The modeling and alignment prescription of the inspiral segments (see
Sec.~\ref{subsubsection:insp_mrd_decomposition}) separately requires us to save the time shift applied to $t(\zeta)$ for each simulation, and model it as a GPR fit, $\delta t(q, e_{-3000M}, \ell_{-1200M})$, which we call \texttt{tsGPR}. This quantity is essential during evaluation to stitch together the inspiral and late-time segment surrogate evaluations. This approach differs from the one used in Ref.~\cite{Nee:2025nmh}, where the time shift was undone in an approximate way, which we refer to as the approximate stitching approach.

\begin{figure}[thb!] %
      \includegraphics{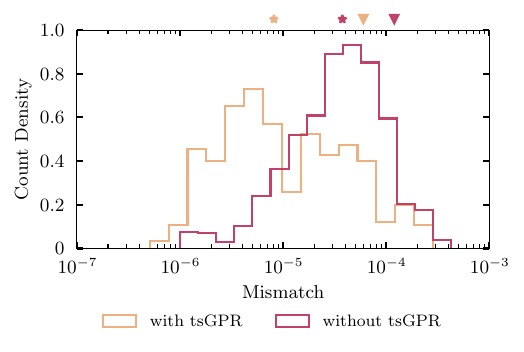}
      \caption{Flat-noise mismatch histograms from a 20-fold cross-validation, for the two different approaches to undo time-shifts during stitching the inspiral and late-time waveform segments, the GPR fit approach (orange) and the approximate approach (maroon). The median mismatch reduces from $3.75 \times 10^{-5}$ to $8.13 \times 10^{-6}$ when using a time-shift model (\texttt{tsGPR}) for stitching, indicating that the GPR fit approach is more accurate than the approximate approach.}
      \label{fig:mismatches_sur_tsGPR_efficiency}
\end{figure}

In Fig.~\ref{fig:mismatches_sur_tsGPR_efficiency}, we compute mismatches of all modeled modes on $27$ points in the sky separately for a surrogate built using the approximate stitching approach and the GPR fit approach and compare them. We find that the GPR fit approach reduces the median mismatch from $3.75 \times 10^{-5}$ to $8.13 \times 10^{-6}$, and therefore we use this approach for \WFModel.

\section{Surrogating residuals for late-time waveforms}
\label{sec:MRD_residuals}
The late-time waveform segment is modeled in the time domain, and the data pieces are not as compressible as the inspiral part. Following the prescription used for \texttt{NRSur2dq1Ecc}~\cite{Islam:2021mha}, we tried to model the residuals of the late-time data pieces with respect to a quasicircular model \WFModelQC~\cite{Varma:2018mmi}, which improved accuracy for that model. The residuals are defined as:
\begin{align}
    & dP^{\text{late-time}}_{\rm residual}(t; \Theta) \nonumber \\
    & = dP^{\text{late-time}}_{\text{q4NoSpin}}(t; \Theta) - dP^{\text{late-time}}_{\text{3dq8}}(t; q),
\end{align}
where $dP$ denotes a data piece, the subscripts q4NoSpin and 3dq8 correspond to \WFModel and \WFModelQC, respectively, and $\Theta \equiv (q, e_{-3000M}, \ell_{-1200M})$.

\begin{figure}[thb!] %
      \includegraphics{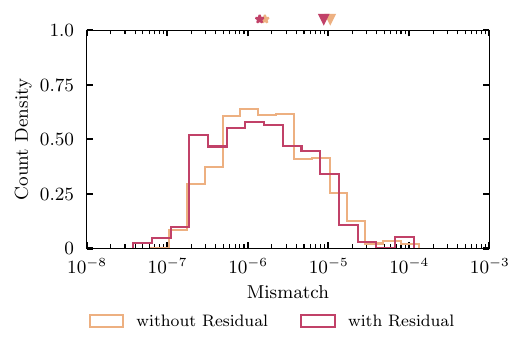}
      \caption{Flat-noise mismatch histograms for the late-time segment of the waveform modes from a 20-fold cross-validation, for the two different approaches to modeling the data pieces, modeling the data pieces directly (orange) and modeling the residuals with respect to \WFModelQC (maroon). The histograms are comparable for either approach, indicating that modeling the residuals does not improve the accuracy of the late-time data pieces.}
      \label{fig:mismatches_sur_MRD}
\end{figure}

A 20-fold cross-validation was performed to assess the accuracy of the residuals model, and the results were compared to the validation errors from the approach of modeling the data pieces directly. The results are shown in Fig.~\ref{fig:mismatches_sur_MRD}. We find that modeling the residuals does not improve the accuracy of the late-time data pieces, and therefore, we do not use this approach for our model.

\section[Time-local parametric fits]{Time-local parametric fits}
\label{sec:INSP_local_fits}
Eccentricity and mean anomaly are time-dependent parameters, which is why we choose to model our data pieces against the values of these parameters at particular reference times $t =-3000M$ and $t = -1200M$ for the eccentricity and mean anomaly, respectively. But the parametric fits are constructed at EI nodes, which are generally at different times than the reference times. Therefore, a more natural choice would be to construct the parametric fits against the ``local'' values of time-dependent parameters at the EI nodes. Indeed, \WFModelPrec~\cite{Varma:2019csw} uses a similar approach to construct the parametric fits using the local values of the spins, and found that it improved the accuracy of the surrogate.

Unlike \WFModelPrec, where the spins as a function of time are constructed via PN evolution, we use the prescription in Ref.~\cite{Shaikh:2023ypz} to compute the eccentricity and mean anomaly as a function of time from the waveform modes. The surrogate can therefore be trained against local values of these parameters at the EI nodes, but during evaluation time, one requires a model for the eccentricity and mean anomaly as a function of the radial phase to evaluate the local values of these parameters at the EI nodes, which can then be used to evaluate the parametric fits for the data pieces.

Reference~\cite{Ravichandran:2026iec} models the eccentricity and mean anomaly as a function of time as a time-domain surrogate, which can be used here to map the parametric fits for the inspiral data pieces at local EI values of radial phase via an additional interpolation against the time data piece. To avoid this additional interpolation, we instead model the eccentricity and mean anomaly as a function of radial phase for the length of the inspiral, and then use the evaluations of this model to evaluate the data pieces via local fits.

Further, since our radial phase satisfies $\zeta \approx \ell - 2\pi$, the local value of $\ell$ at a given EI node of an inspiral data piece is always $\approx \zeta_{\mathrm{EI}} + 2\pi$, where $\zeta_{\mathrm{EI}}$ is the radial phase of the EI node. This means that for a parametric fit at a particular EI node of an inspiral data piece, all the data gets mapped to the same local value of $\ell$ for that EI node, which is $\approx \zeta_{\mathrm{EI}} + 2\pi$. This is a problem since this underspecifies a three-dimensional function of $(q, e_{-3000M}, \ell_{-1200M})$ to a two-dimensional function of $(q, e_{-3000M})$ at that EI node. Therefore, we model the fits against the local values of eccentricity and the time data piece. We try the following two approaches of building local fits:
\begin{itemize}
    \item \texttt{Ecc}: \[ (\log q, e_{-3000M}, \ell_{-1200M}) \rightarrow (\log q, e(\zeta_{\mathrm{EI}}), \ell_{-1200M}) \]
    \item \texttt{EccTime}: \[ (\log q, e_{-3000M}, \ell_{-1200M}) \rightarrow (\log q, e(\zeta_{\mathrm{EI}}), t^{\rm inspiral}(\zeta_{\mathrm{EI}})) \]
\end{itemize}

\begin{figure}[thb!] %
      \includegraphics{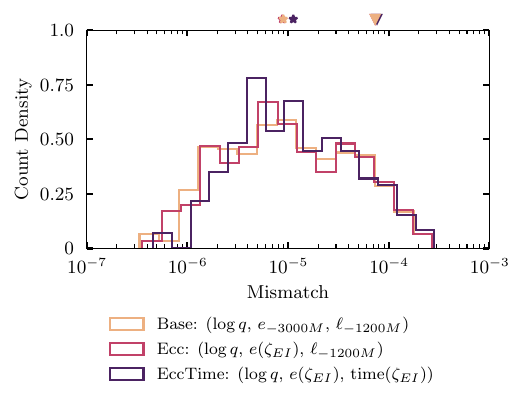}
      \caption{Flat-noise mismatch histograms from a 20-fold cross-validation, for the three different approaches to constructing the parametric fits, using the reference values of $(\log q, e_{-3000M}, \ell_{-1200M})$ (orange), using local values of $(\log q, e(\zeta_{\mathrm{EI}}), \ell_{-1200M})$ (maroon), and using local values of $(\log q, e(\zeta_{\mathrm{EI}}), t^{\rm inspiral}(\zeta_{\mathrm{EI}}))$ (violet). The histograms are comparable for all three approaches, indicating that using the reference values of $(\log q, e_{-3000M}, \ell_{-1200M})$ is sufficient for constructing the parametric fits for the inspiral data pieces.}
      \label{fig:mismatches_sur_InspiralLF}
\end{figure}

We conduct a 20-fold cross-validation to assess the accuracy of these two approaches, and compare them to the approach of using the reference values of $(\log q, e_{-3000M}, \ell_{-1200M})$ for the parametric fits. The results are shown in Fig.~\ref{fig:mismatches_sur_InspiralLF}. We find that the original approach of using the parameters at particular reference times performs as well as the other two local fitting approaches. We therefore use this approach for our model because the latter two approaches come at the additional cost of building and evaluating two additional surrogate models for the dynamics in the radial-phase domain. 
That being said, such fitting techniques may be useful for future models, for example the aligned-spin eccentric parameter space, and the eccentric-precessing systems, where the spins are additionally time dependent, given that this approach has already proven useful in the gravitational waveform surrogate for precessing BBH systems~\cite{Varma:2019csw,Blackman:2017pcm,Blackman:2017dfb}.

\end{document}